\documentclass[11pt,reqno,UTF8,twoside]{amsart}

\usepackage{mathrsfs}
\usepackage{amsfonts,amssymb,amsmath,amsthm,mathtools,bm}
\usepackage{cite}
\usepackage{geometry}
\usepackage{indentfirst}
\usepackage{setspace}
\usepackage{enumitem}
\usepackage{appendix}
\usepackage{graphicx,float,booktabs,array}
\usepackage{tikz}
\usetikzlibrary{calc,patterns,decorations.pathreplacing,arrows.meta,positioning}
\usepackage{caption}
\usepackage[
  colorlinks=true,
  linkcolor=magenta,
  citecolor=cyan,
  hypertexnames=false
]{hyperref}

\allowdisplaybreaks[2]
\makeatletter
\@namedef{subjclassname@2020}{\textup{2020} Mathematics Subject
  Classification}
\makeatother

\newtheorem{theorem}{Theorem}[section]
\newtheorem{lemma}[theorem]{Lemma}
\newtheorem{proposition}[theorem]{Proposition}
\newtheorem{corollary}[theorem]{\bfseries Corollary}
\newtheorem{remark}[theorem]{\bfseries Remark}
\theoremstyle{definition}

\newtheorem{example}[theorem]{Example}
\numberwithin{equation}{section}
\newcommand{\bbZ}{\mathbb Z}
\newcommand{\bbR}{\mathbb R}
\newcommand{\bbC}{\mathbb C}

\newcommand{\one}{\mathbf 1}
\newcommand{\dist}{\operatorname{dist}}

\newcommand{\diag}{\operatorname{diag}}

\newcommand{\Ran}{\operatorname{Ran}}

\newcommand{\im}{\operatorname{Im}}
\newcommand{\la}{\langle}
\newcommand{\ra}{\rangle}

\newcommand{\diam}{\operatorname{diam}}
\newcommand{\pp}{\mathrm{pp}}
\newcommand{\E}{\mathbb E}
\newcommand{\Prob}{\mathbb P}
\title[]{Localization for Anderson Models with Power-Law Hopping at Non-Subcritical Decay Exponents}
\author[]{Huajian Jiang}
\address[H.J.]{School of Mathematics, Sichuan University, Chengdu 610064, China}
\email{huajianjiang@scu.edu.cn}
\author[]{Yunfeng Shi}
\address[Y.S.]{School of Mathematics, Sichuan University, Chengdu 610064, China}
\email{yunfengshi@scu.edu.cn}
\date{\today}
\begin{document}
\keywords{Anderson localization, power-law hopping, long-range random operators, H\"older continuity, spectral averaging, Schur complements}
\subjclass[2020]{Primary 47B80; Secondary 81Q10, 82B44}
\begin{abstract}
We consider the random operator
\[
(H_{\lambda,\omega}u)(x)=\lambda\sum_{y\in\bbZ^d}T(x,y)u(y)+V_x(\omega)u(x),
\qquad x\in\bbZ^d,\quad\lambda>0,
\]
where the random variables $V_x$ are independent and identically distributed with a $\rho$-H\"older continuous law $\mu$, $0<\rho\le1$, and $T$ is a deterministic self-adjoint operator satisfying $|T(x,y)|\lesssim(1+|x-y|)^{-r}$ (with $|\cdot|$ denoting the maximum norm). The hopping matrix $T$ need not be translation invariant.
For $r>d/\rho$ and each fixed $0\le\sigma<r-d/\rho$, we prove that, for sufficiently small $\lambda>0$, $H_{\lambda,\omega}$ almost surely has pure point spectrum, all its eigenvalues are simple, and every eigenfunction satisfies
\[
\sum_{x\in\bbZ^d}|\psi(x)|(1+|x|)^\sigma<\infty.
\]
At the critical exponent $r=d/\rho$, assume $0<\rho<1$ and fix $\sigma\ge0$. Suppose that, for some $\beta>3d+2+(2+\sigma)\rho$,
\[
\sup_{a\in\bbR}\mu([a,a+h])\lesssim h^\rho[\log(1/h)]^{-\beta}
\quad\text{for sufficiently small }h>0.
\]
Then, for sufficiently small $\lambda>0$, the same spectral conclusion holds and every eigenfunction satisfies
\[
\sum_{x\in\bbZ^d}|\psi(x)|[1+\log(1+|x|)]^\sigma<\infty.
\]
\end{abstract}
\maketitle
\enlargethispage{2pt}

\section{Introduction}\label{sec:intro}
Consider the random operator
\begin{equation}\label{eq:model}
H_{\lambda,\omega}=V_\omega+\lambda T\quad\text{on }\ell^2(\bbZ^d),\qquad\lambda>0,
\qquad (V_\omega u)(x)=V_x(\omega)u(x),
\end{equation}
where the random variables $V_x$ are independent with common Borel probability law $\mu$ on $\bbR$. Here $\lambda^{-1}$ is the disorder strength. Throughout the paper, $|x|=\max_{1\le i\le d}|x_i|$, and $T$ is a deterministic self-adjoint matrix satisfying
\begin{equation}\label{eq:hopping}
|T(x,y)|\lesssim(1+|x-y|)^{-r},\qquad x,y\in\bbZ^d.
\end{equation}
Throughout the paper, $a\lesssim b$ means that $a\le Cb$ for some constant $C>0$ that may depend on the fixed parameters but is independent of $\lambda$.
We assume $r>d$. Thus $T$ is bounded and self-adjoint, and $H_{\lambda,\omega}$ is self-adjoint on
\[
D(V_\omega)=\left\{u\in\ell^2(\bbZ^d):\sum_x|V_x(\omega)u(x)|^2<\infty\right\}.
\]

For $h>0$, let
\begin{equation}\label{eq:concentration}
S_\mu(h)=\sup_{a\in\bbR}\mu([a,a+h]).
\end{equation}
We call $\mu$ $\rho$-H\"older continuous if $S_\mu(h)\lesssim h^\rho$ for sufficiently small $h>0$.

The study of disorder-induced localization goes back to Anderson's seminal work \cite{Anderson1958}. Models with random site energies and power-law hopping arise in the study of Frenkel excitons and magnons \cite{Rodriguez2003}, as well as neutral dipolar excitations \cite{Titum2018}. For dipolar hopping decaying as $|x-y|^{-3}$, the average number of resonant sites around a given site is estimated to be much less than one at strong disorder in dimensions $d<3$, and to grow logarithmically with the linear system size in $d=3$ \cite{Levitov1990,Titum2018}. For a two-dimensional model with anisotropic dipolar hopping decaying as $|x-y|^{-2}$ and time-reversal symmetry, scaling arguments and numerical diagonalization indicate superdiffusive transport at weak disorder and diffusive transport with fractal delocalized eigenstates at strong disorder \cite{Deng2024}. Our setting includes deterministic dipolar hopping decaying as $|x-y|^{-3}$ on one- and two-dimensional lattices with i.i.d. site energies of bounded density. It also includes deterministic power-law hopping with $r>d$ and i.i.d.\ site energies with the Cauchy distribution used in Lloyd's model \cite{Lloyd1969}.

The operator \eqref{eq:model} includes the usual finite-range Anderson model and the fractional Anderson model. For $T=(-\Delta)^s$ with $0<s<1$, the off-diagonal matrix elements decay in magnitude as $|x-y|^{-d-2s}$ \cite[Theorem~2.2]{GebertRojasMolina2020}, so \eqref{eq:hopping} holds with $r=d+2s$. Disertori, Maturana Escobar, and Rojas-Molina \cite[Theorem~1]{DisertoriMaturanaRojas2024} bounded fractional moments of the Green's function for this model at strong disorder in terms of the two-point function of a long-range self-avoiding walk. In one dimension, Jak\v{s}i\'{c} and Molchanov \cite{JaksicMolchanov1999} established pure point spectrum under suitable assumptions when the off-diagonal matrix elements decay as $|x-y|^{-r}$ with $r>8$. More recently, Jiang and Shi \cite{JiangShi2026} proved localization at every disorder strength for hopping amplitudes $|x-y|^{-r}$ with $r>3/2$ and uniformly distributed random potentials. In arbitrary dimension, Aizenman and Molchanov \cite{AizenmanMolchanov1993} developed the seminal fractional-moment method and established strong-disorder localization for power-law hopping under additional regularity and absolute continuity assumptions on the single-site distribution. For H\"older continuous distributions, including singular continuous laws, Shi \cite{Shi2021} established power-law localization using multiscale analysis, initiated by Fr\"ohlich and Spencer \cite{FrohlichSpencer1983}. However, his result requires $r$ to be much larger than $d/\rho$.

For a fractional moment of order $q$, the power-law hopping bound ensures $\sup_x\sum_y|T(x,y)|^q<\infty$ when $rq>d$, while the $\rho$-H\"older concentration bound controls the single-site inverse moments when $q<\rho$. There exists $q$ with $d/r<q<\rho$ if and only if $r>d/\rho$, suggesting a natural range for localization. As in the critical dipolar case \cite{Levitov1990,Titum2018}, resonance counting provides a heuristic for the endpoint. The expected number of resonant sites in the $k$-th dyadic shell is bounded by a constant times $2^{kd}S_\mu(C2^{-kr})$, where $C>0$ is fixed. At $r=d/\rho$, this gives an $O(1)$ bound under the H\"older condition and a summable $O(k^{-\beta})$ bound under its logarithmic strengthening with $\beta>1$. These observations lead to two questions about localization at sufficiently strong disorder:
\begin{enumerate}
\item[(i)] Does localization hold throughout $r>d/\rho$ under the $\rho$-H\"older concentration bound alone?
\item[(ii)] At $r=d/\rho$, with $0<\rho<1$, does localization hold under the stronger concentration bound $S_\mu(h)\lesssim h^\rho[\log(1/h)]^{-\beta}$ for sufficiently large $\beta$?
\end{enumerate}

\emph{We answer both questions affirmatively.}
For i.i.d.\ potentials, we relax the single-site assumptions of \cite{AizenmanMolchanov1993} and reduce the lower bound on $r$ in \cite{Shi2021} to $d/\rho$, while also treating the critical case $r=d/\rho$ under a logarithmically strengthened concentration bound.

\subsection{Main results}
For $\sigma\ge0$, define
\[
\ell^1_\sigma=\left\{u:\sum_x(1+|x|)^\sigma|u(x)|<\infty\right\},
\qquad
\ell^1_{\log,\sigma}=\left\{u:\sum_x[1+\log(1+|x|)]^\sigma|u(x)|<\infty\right\}.
\]

\begin{theorem}\label{thm:super}
Let $0<\rho\le1$, suppose $r>d/\rho$, and fix $0<\sigma<r-d/\rho$. Assume \eqref{eq:hopping} and
\begin{equation}\label{eq:holder}
S_\mu(h)\lesssim h^\rho\qquad\text{for sufficiently small }h>0.
\end{equation}
Then there exists $\lambda_0>0$ such that for every fixed $0<\lambda<\lambda_0$, almost surely $H_{\lambda,\omega}$ has pure point spectrum, all its eigenvalues are simple, and every eigenfunction belongs to $\ell^1_\sigma$.
\end{theorem}

\begin{theorem}\label{thm:critical}
Let $0<\rho<1$, suppose $r=d/\rho$, and fix $\sigma\ge0$ and $\beta$ with
\begin{equation}\label{eq:beta}
\beta>3d+2+(2+\sigma)\rho.
\end{equation}
Assume \eqref{eq:hopping} and
\begin{equation}\label{eq:logholder}
S_\mu(h)\lesssim h^\rho[\log(1/h)]^{-\beta}\qquad\text{for sufficiently small }h>0.
\end{equation}
Then there exists $\lambda_0>0$ such that for every fixed $0<\lambda<\lambda_0$, almost surely $H_{\lambda,\omega}$ has pure point spectrum, all its eigenvalues are simple, and every eigenfunction belongs to $\ell^1_{\log,\sigma}$.
\end{theorem}

\begin{remark}\label{rem:examples}
Example~\ref{ex:density} gives an absolutely continuous probability measure satisfying \eqref{eq:logholder}, but not \eqref{eq:holder} with any exponent $\rho'>\rho$. Thus, at $r=d/\rho$, Theorem~\ref{thm:critical} applies to this measure, whereas Theorem~\ref{thm:super} does not.

\end{remark}

\begin{remark}\label{rem:endpoint}
The restriction $\rho<1$ in Theorem~\ref{thm:critical} is necessary for \eqref{eq:logholder} to hold. Indeed, covering a bounded interval $J$ with $\mu(J)>0$ by intervals of length $h$ gives
\[
\mu(J)\le (|J|/h+2)S_\mu(h).
\]
Thus $S_\mu(h)=o(h)$ as $h\downarrow0$ is impossible, whereas \eqref{eq:logholder} would imply this at $\rho=1$.

At $r=d$, we conjecture that there exists a model in which the common
distribution of the site potentials has a bounded density and the pure
point conclusion fails almost surely for arbitrarily small $\lambda>0$.
\end{remark}

\subsection{Main ideas of the proof}
\emph{Our proof combines single-site spectral averaging with a multiscale construction that eliminates nonresonant components by Schur complementation.} Lemma~\ref{lem:average} uses the rank-one resolvent formula (cf.\ \cite[Lemma~2.2]{AizenmanMolchanov1993}) to bound the spectral average in terms of the concentration function $S_\mu$. For classical rank-one spectral averaging with respect to Lebesgue measure, see \cite[Theorem~I.8]{Simon1995}. Our proof uses a multiscale approach, a method introduced into the study of Anderson localization by Fr\"ohlich and Spencer \cite{FrohlichSpencer1983}. The use of connected components to organize resonances across scales is similar in spirit to Imbrie's construction of resonant blocks \cite{Imbrie2016}. As in Imbrie and Mavi \cite{ImbrieMavi2016}, we use iterated Schur complementation. At each scale, we partition the remaining sites into connected components and eliminate the nonresonant ones by taking a Schur complement. Proposition~\ref{prop:detinduction}(ii) gives uniform off-diagonal power-law decay estimates for the Schur complements and uniform weighted $\ell^1$ bounds for the extension vectors. Proposition~\ref{prop:tails}(i) gives a uniform exponential tail bound for the size of the resonant component containing a given site.

To apply spectral averaging over $V_o$, we retain $o$ at every scale and make all elimination decisions independently of $V_o$. For any fixed bounded interval $I$, Proposition~\ref{prop:stabilization} shows that, for almost every $\omega$ and for $\nu_{\omega,o}$-almost every $E\in I$, the component containing $o$ eventually stabilizes to a finite set. The proof combines the bounds on component sizes with spectral averaging over $V_o$ conditional on the other site potentials. Here $\nu_{\omega,o}$ is the spectral measure of $H_{\lambda,\omega}$ at $e_o$.

Once the component has stabilized, the Schur complements restricted to this finite set converge to a self-adjoint matrix, and the associated extension vectors converge in the corresponding weighted $\ell^1$ space. Lemma~\ref{lem:limitlift} extends each nonzero vector in the null space of the limiting matrix to an eigenfunction of the original operator. Together with Lemma~\ref{lem:zeroinverse}, this yields pure point spectrum. Rank-one spectral averaging gives simplicity, which, combined with the weighted estimates, yields the asserted decay for every eigenfunction.

\subsection*{Organization of the paper}
Section~\ref{sec:prelim} introduces the notation and multiscale construction and states the four auxiliary results used in the proofs of the main theorems. Section~\ref{sec:closure} proves Theorems~\ref{thm:super} and~\ref{thm:critical}. Section~\ref{app:averaging} proves the spectral averaging estimate in Lemma~\ref{lem:average}. Section~\ref{app:deterministic} develops Schur elimination and proves Proposition~\ref{prop:detinduction}. Section~\ref{sec:prob} establishes the component probability bounds in Proposition~\ref{prop:tails}, and Section~\ref{sec:geometry} proves the stabilization result in Proposition~\ref{prop:stabilization}. Appendix~\ref{sec:examples} gives an example of a single-site distribution satisfying the logarithmically strengthened concentration bound in Theorem~\ref{thm:critical}.

\section{Notation, construction, and auxiliary results}\label{sec:prelim}
\subsection{Notation and conventions}
\begin{itemize}
\item We write $\mathbb N_0=\{0,1,2,\ldots\}$, $|x|=\max_{1\le i\le d}|x_i|$ and $\la x\ra=1+|x|$ for $x\in\bbZ^d$.
\item For a finite set $B\subset\bbZ^d$, $|B|$ denotes its cardinality. The symbol $\sqcup$ denotes disjoint union. We write $B^c=\bbZ^d\setminus B$ and
\[
\dist(B,D)=\inf\{|x-y|:x\in B,\ y\in D\}.\qquad \dist(x,y):=|x-y|\quad(x,y\in\bbZ^d).
\]
For a nonempty set $B\subseteq\bbZ^d$, define
\[
\diam B:=\sup_{x,y\in B}|x-y|.
\]
\item The vector at a site $x$ is denoted by $e_x$. We use the convention that inner products are linear in the second argument. For vectors $u,v$, the rank-one operator $|u\rangle\langle v|$ is defined by
\[
|u\rangle\langle v|f=\langle v,f\rangle u.
\]
\item For $B\subseteq S\subseteq\bbZ^d$, let $\iota_B:\ell^2(B)\to\ell^2(\bbZ^d)$ denote extension by zero. We identify vectors in $\ell^2(B)$ with their zero extensions to $\ell^2(S)$. For the operators considered below, $H_B$ denotes the compression of $H$ to $\ell^2(B)$, with domain
\[
D(H_B)=\left\{u\in\ell^2(B):\sum_{x\in B}|H(x,x)|^2|u(x)|^2<\infty\right\}.
\]
For a matrix $J$ indexed by $S$ and subsets $B,C\subseteq S$, write
\[
J_{BC}:=(J(x,y))_{x\in B,\,y\in C},\qquad J_B:=J_{BB}.
\]
We write $J_{xB}:=J_{\{x\},B}$.
\item For a bounded operator $A$, $\|A\|$ denotes its operator norm.
\item For a self-adjoint operator $H$ on a Hilbert space $\mathcal H$ and a Borel set $J\subseteq\bbR$, let $\one_J(H)$ denote the spectral projection associated with $J$. For $\varphi\in\mathcal H$, define the spectral measure by
\[
\mu_{H,\varphi}(J):=\la\varphi,\one_J(H)\varphi\ra.
\]
\item For a self-adjoint operator $A$, let $\sigma(A)$ denote its spectrum and $\sigma_{\pp}(A)$ its point spectrum. For $z\in\mathbb C\setminus\sigma(A)$, define the Green operator and Green function by
\[
G_A(z):=(A-z)^{-1},\qquad G_A(z;x,y):=\langle e_x,G_A(z)e_y\rangle.
\]
\item For a self-adjoint operator $A$, define by spectral calculus
\[
|A|:=(A^2)^{1/2},\qquad
\operatorname{sgn}(A):=\one_{(0,\infty)}(A)-\one_{(-\infty,0)}(A).
\]
If $0\notin\sigma(A)$, define $|A|^{-1/2}$ by spectral calculus.
\item We write $\Prob$ and $\E$ for probability and expectation with respect to the product law of the random potential. Conditional expectations are specified by the variables being fixed.
\item We write $a\gtrsim b$ if $b\lesssim a$, and $a_n\asymp b_n$ if $a_n\lesssim b_n$ and $b_n\lesssim a_n$.
\item Empty products are understood to equal $1$.
\end{itemize}

\subsection{Spectral averaging}
\begin{lemma}\label{lem:average}
Let $A$ be a self-adjoint operator on a Hilbert space $\mathcal H$, and let $b\in\mathcal H$. Set
\[
K_t=\begin{pmatrix}t&b^*\\b&A\end{pmatrix}\quad\text{on }\bbC\oplus\mathcal H,\qquad e_0=(1,0),\qquad
\nu_t(J)=\la e_0,\one_J(K_t)e_0\ra.
\]
Then, if \eqref{eq:holder} holds,
\begin{equation}\label{eq:average}
\int\nu_t(J)\,d\mu(t)\lesssim |J|^\rho.
\end{equation}
If \eqref{eq:logholder} holds, then, for sufficiently short intervals $J$,
\begin{equation}\label{eq:logaverage}
\int\nu_t(J)\,d\mu(t)\lesssim |J|^\rho[\log(1/|J|)]^{-\beta}.
\end{equation}
The same bounds hold with $t$ replaced by $t+c$, $c\in\bbR$.
\end{lemma}
Its proof is given in Section~\ref{app:averaging}.
\subsection{Schur complements and scales}
For $t\in\bbR$ and $A\subseteq\bbZ^d$ such that $H_A-t$ has a bounded inverse, set $R:=\bbZ^d\setminus A$ and define the Schur complement
\begin{equation}\label{eq:schurdef}
S^A(t):=H_{RR}-tI_R-H_{RA}G_{H_A}(t)H_{AR}.
\end{equation}
For $B\subseteq R$ and $x,y\in R$, write
\[
S_B^A(t):=\bigl(S^A(t)\bigr)_{BB},\qquad
S^A(t;x,y):=\langle e_x,S^A(t)e_y\rangle.
\]
For $x\in R$, define the row vector
\begin{equation}\label{eq:lift}
\ell_x^A(t):=(e_x^*,-H_{xA}G_{H_A}(t)),
\end{equation}
with respect to the decomposition $\ell^2(\bbZ^d)=\ell^2(R)\oplus\ell^2(A)$. For $y\in\bbZ^d$, write $\ell_x^A(t;y):=\ell_x^A(t)e_y$.
For $S\subseteq\bbZ^d$ and $L\ge1$, define the graph
\[
G_L(S):=\bigl(S,\{\{x,y\}:x,y\in S,\ 0<|x-y|\le L\}\bigr).
\]
Connected components below are taken in $G_L(S)$.

Set
\begin{equation}\label{eq:p}
p:=2r+1.
\end{equation}
We use two sets of parameters. In the setting of Theorem~\ref{thm:super}, choose $a',a,\alpha$ and an initial positive integer $L_0$ such that
\begin{equation}\label{eq:superparams}
\frac d\rho<a'<a<r-\sigma,\qquad 1<\alpha<\frac{a'\rho}{d},
\qquad L_n=\lceil L_0^{\alpha^n}\rceil,\quad\delta_n=L_n^{-a}.
\end{equation}
Such a choice of $a',a,\alpha$ is possible since $\sigma<r-d/\rho$. Set $w(x)=\la x\ra^\sigma$. In the setting of Theorem~\ref{thm:critical}, choose
\begin{equation}\label{eq:critparams}
1+\sigma<a<\frac{\beta-3d-2}{\rho}-1,
\qquad j_n=n+n_0,\quad L_n=4^{j_n},\quad\delta_n=L_n^{-r}j_n^a,
\end{equation}
where $n_0$ is a positive integer. Set $w(x)=[1+\log(1+|x|)]^\sigma$. By \eqref{eq:beta}, $1+\sigma<(\beta-3d-2)/\rho-1$, so such an $a$ exists. Define
\begin{equation}\label{eq:gatecost}
(g_n,P)=
\begin{cases}
(\delta_n^\rho,p\rho),&\text{under \eqref{eq:superparams}},\\
(\delta_n^\rho j_n^{-\beta},p\rho+1),&\text{under \eqref{eq:critparams}}.
\end{cases}
\end{equation}
In both cases, the weight $w$ satisfies
\begin{equation}\label{eq:submult}
w(x)\ge1,\qquad w(x+y)\le w(x)w(y),\qquad x,y\in\bbZ^d.
\end{equation}
Set
\[
\ell^1(w):=\left\{f:\bbZ^d\to\mathbb C:\sum_{x\in\bbZ^d}|f(x)|w(x)<\infty\right\}.
\]

\subsection{The elimination procedure}\label{sec:algorithm}
Choose $h_n=2^{-m_n}$, $m_n\in\mathbb Z$, satisfying
\begin{equation}\label{eq:mesh}
\delta_n/32<h_n\le\delta_n/16,
\end{equation}
and set
\[
\mathcal I_n:=\{[jh_n,(j+1)h_n):j\in\bbZ\},\qquad
I_n(E):=\overline{J_n(E)},\quad E\in J_n(E)\in\mathcal I_n,\quad E\in\bbR.
\]
For sufficiently large $L_0$ in \eqref{eq:superparams}, or $n_0$ in \eqref{eq:critparams}, $h_{n+1}<h_n$ and $h_n/h_{n+1}\in\mathbb N$. Hence
\[
J_{n+1}(E)\subseteq J_n(E),\qquad I_{n+1}(E)\subseteq I_n(E).
\]
Fix $E\in\bbR$, and write $I_n:=I_n(E)$.

Fix $o\in\bbZ^d$. At stage $0$, define
\[
A_0:=\left\{x\ne o:\inf_{t\in I_0}|V_x+\lambda T(x,x)-t|\ge2\delta_0\right\},
\qquad R_0:=\bbZ^d\setminus A_0,\quad \Lambda_0:=\{o\}.
\]
For $n\ge1$, let $\mathcal C_n$ be the connected components of the graph
\[
\bigl(R_{n-1},\{\{x,y\}:x,y\in R_{n-1},\ 0<|x-y|\le L_n\}\bigr).
\]
Define
\begin{equation}\label{eq:algorithmtest}
\mathcal P_n:=\left\{B\in\mathcal C_n:
|B|<\infty,\ o\notin B,\
\inf_{t\in I_n}\dist(0,\sigma(S_B^{A_{n-1}}(t)))\ge\delta_n|B|^p\right\}.
\end{equation}
Set
\[
D_n:=\bigcup_{B\in\mathcal P_n}B,\qquad
A_n:=A_{n-1}\cup D_n,\qquad R_n:=R_{n-1}\setminus D_n,
\]
and let $\Lambda_n\in\mathcal C_n$ satisfy $o\in \Lambda_n$. Then
\[
\Lambda_n\subseteq R_n,\qquad \Lambda_{n-1}\subseteq \Lambda_n,\qquad
A_{n-1}\subseteq A_n,\qquad R_n\subseteq R_{n-1}.
\]
We also write $A_n(E),R_n(E),\Lambda_n(E)$ to display the energy dependence.

\begin{proposition}\label{prop:detinduction}
Choose the parameters as in \eqref{eq:superparams} or \eqref{eq:critparams}. For sufficiently large $L_0$ in \eqref{eq:superparams}, or sufficiently large $n_0$ in \eqref{eq:critparams}, and sufficiently small $\lambda>0$, the following hold.
\begin{enumerate}
\item[(i)] For every $n\ge0$, $E\in\bbR$, $t\in I_n(E)$, and $\omega$,
\[
0\notin\sigma(H_{A_n(E)}-t).
\]
\item[(ii)] For every $n\ge0$, $E\in\bbR$, $t\in I_n(E)$, and $\omega$, we have
\begin{equation}\label{eq:uniform}
\begin{aligned}
&|S^{A_n(E)}(t;x,y)|\lesssim\lambda\la x-y\ra^{-r},\qquad x,y\in R_n(E),\quad x\ne y,\\
&\sup_{x\in R_n(E)}\sum_{y\in\bbZ^d}|\ell_x^{A_n(E)}(t;y)|w(x-y)\le2.
\end{aligned}
\end{equation}
Moreover, for every $t\in I_{n+1}(E)$ and $x,y\in R_{n+1}(E)$,
\begin{equation}\label{eq:schur-increment}
|S^{A_{n+1}(E)}(t;x,y)-S^{A_n(E)}(t;x,y)|
\lesssim\lambda^2\delta_{n+1}^{-1}L_{n+1}^{-2r}.
\end{equation}
\item[(iii)] For every $t\in\bbR$, $x\in\bigcap_{n\ge0}R_n(t)$, and $\omega$, there exists a row $\ell_x(t)$ satisfying
\[
\sum_{y\in\bbZ^d}|\ell_x(t;y)|w(x-y)<\infty,
\]
and
\[
\lim_{n\to\infty}\sum_{y\in\bbZ^d}
|\ell_x^{A_n(t)}(t;y)-\ell_x(t;y)|w(x-y)=0.
\]
\end{enumerate}
\end{proposition}
The proof is given in Section~\ref{app:deterministic}.
\subsection{Component-size estimates}
Set $\eta:=\rho(a-a')$ under \eqref{eq:superparams}, and $\eta:=P+1/2$ under \eqref{eq:critparams}.
For $R>0$, let $s(R)=\min\{k\ge1:R\le L_k\}$, and, for $C_*>0$, define
\begin{equation}\label{eq:treekernel}
K(R)=
\begin{cases}
C_*L_{s(R)-1}^{-a'\rho},&\text{under \eqref{eq:superparams}},\\
C_*L_{s(R)-1}^{-d}j_{s(R)-1}^{a\rho-\beta+\eta},&\text{under \eqref{eq:critparams}}.
\end{cases}
\end{equation}
Set $K(0):=0$ and define
\begin{equation}\label{eq:Q-definition}
Q:=\mathrm e\sup_{x\in\bbZ^d}\sum_{\substack{y\in\bbZ^d\\y\ne x}}K(|x-y|).
\end{equation}
Here $\mathrm e=\exp(1)$.

For $x\in\bbZ^d$ and $n,m\ge1$, set
\[
\mathcal E_{x,n,m}:=
\{\omega:\exists B\in\mathcal C_n(\omega),\ x\in B,\ |B|\ge m\}.
\]
\begin{proposition}\label{prop:tails}
Fix $C_*>0$ sufficiently large. Under \eqref{eq:superparams}, for sufficiently large $L_0$, or under \eqref{eq:critparams}, for sufficiently large $n_0$, the following hold.
\begin{enumerate}
\item[(i)] For $x\in\bbZ^d$ and $n,m\ge1$,
\begin{equation}\label{eq:tails}
\Prob(\mathcal E_{x,n,m})\lesssim Q^{m-1},
\end{equation}
uniformly in $x,n,m,E$.
\item[(ii)] Almost surely, $|B|<\infty$ for every $n\ge1$, $E\in\bbR$, and $B\in\mathcal C_n(E,\omega)$.
\end{enumerate}
\end{proposition}
The proof is given in Section~\ref{sec:prob}.
\subsection{Stabilization of \texorpdfstring{$\Lambda_n$}{Lambda-n}}
For fixed $o\in\bbZ^d$, set
\[
\mathcal F_o:=\sigma(V_x:x\ne o),\qquad H^{(o)}:=H_{\bbZ^d\setminus\{o\}}.
\]
Set
\[
\nu_{\omega,o}(J):=\langle e_o,\one_J(H_{\lambda,\omega})e_o\rangle,\qquad
\nu_{\omega,o}(\bbR)=1,
\]
for Borel sets $J\subseteq\bbR$. For sufficiently small $h>0$, define
\[
\Phi(h):=\begin{cases}
h^\rho,&\text{under \eqref{eq:superparams}},\\
h^\rho[\log(1/h)]^{-\beta},&\text{under \eqref{eq:critparams}}.
\end{cases}
\]
For fixed $(V_x)_{x\ne o}$, let $\nu_{o,t,H^{(o)}}$ denote the spectral measure at $e_o$ with $V_o=t$.
Let $I\subset\bbR$ be a bounded interval. Choose the initial scale and $\lambda$ as in Propositions~\ref{prop:detinduction} and~\ref{prop:tails}.
\begin{proposition}\label{prop:stabilization}
For $\Prob$-almost every $\omega$ and $\nu_{\omega,o}$-almost every $E\in I$, there exist $N=N(E,\omega)\in\mathbb N$ and a finite set $\Lambda_\infty=\Lambda_\infty(E,\omega)\ni o$ such that
\[
\Lambda_n(E,\omega)=\Lambda_\infty\quad(n\ge N),\qquad
\bigcap_{n\ge0}R_n(E,\omega)=\Lambda_\infty.
\]
\end{proposition}
The proof is given in Section~\ref{sec:geometry}.

\section{Proofs of the main theorems}\label{sec:closure}
\begin{lemma}\label{lem:limitlift}
Fix $(E,\omega)$ such that, for some $N$ and finite $\Lambda_\infty$,
\[
\Lambda_n(E,\omega)=\Lambda_\infty\quad(n\ge N),\qquad
\bigcap_{n\ge0}R_n(E,\omega)=\Lambda_\infty.
\]
Then there exist a self-adjoint matrix $S_{\Lambda_\infty}$ on $\ell^2(\Lambda_\infty)$ and an injective linear map
\[
L:\ell^2(\Lambda_\infty)\longrightarrow D(H)\cap\ell^1(w)
\]
such that, for every $v\in\ell^2(\Lambda_\infty)$,
\begin{equation}\label{eq:limitlift}
(Lv)|_{\Lambda_\infty}=v,\qquad (H-E)Lv=\iota_{\Lambda_\infty}S_{\Lambda_\infty}v.
\end{equation}
\end{lemma}
\begin{proof}
For $x\in \Lambda_\infty$, Proposition~\ref{prop:detinduction}(iii) gives a row vector $\ell_x$ such that
\[
\sum_y|\ell_x^{A_n}(E;y)-\ell_x(y)|w(x-y)\xrightarrow[n\to\infty]{}0.
\]
By \eqref{eq:submult} and $w(y-x)=w(x-y)$,
\begin{equation}\label{eq:lift-weighted-limit}
\sum_y|\ell_x^{A_n}(E;y)-\ell_x(y)|w(y)
\le w(x)\sum_y|\ell_x^{A_n}(E;y)-\ell_x(y)|w(x-y)\xrightarrow[n\to\infty]{}0.
\end{equation}
By \eqref{eq:submult} and \eqref{eq:uniform},
\[
\sum_y|\ell_x^{A_n}(E;y)|w(y)\le2w(x).
\]
Together with \eqref{eq:lift-weighted-limit}, this gives $\ell_x^*\in\ell^1(w)$.
By Proposition~\ref{prop:detinduction}(ii), for $n\ge N$,
\[
\begin{aligned}
&\left\|S^{A_{n+1}}(E)|_{\Lambda_\infty\times\Lambda_\infty}
-S^{A_n}(E)|_{\Lambda_\infty\times\Lambda_\infty}\right\|\\
&\quad\le|\Lambda_\infty|\max_{x,y\in\Lambda_\infty}
|S^{A_{n+1}}(E;x,y)-S^{A_n}(E;x,y)|
\lesssim|\Lambda_\infty|\lambda^2\delta_{n+1}^{-1}L_{n+1}^{-2r}.
\end{aligned}
\]
Hence, by \eqref{eq:superparams}--\eqref{eq:critparams},
\[
\sum_{n\ge N}\|S^{A_{n+1}}(E)|_{\Lambda_\infty\times \Lambda_\infty}-S^{A_n}(E)|_{\Lambda_\infty\times \Lambda_\infty}\|
\lesssim|\Lambda_\infty|\lambda^2\sum_{n\ge N}\delta_{n+1}^{-1}L_{n+1}^{-2r}<\infty.
\]
Consequently, in operator norm,
\begin{equation}\label{eq:core-operator-limit}
S_{\Lambda_\infty}:=\lim_{n\to\infty}S^{A_n}(E)|_{\Lambda_\infty\times \Lambda_\infty}
=S_{\Lambda_\infty}^*.
\end{equation}

By \eqref{eq:uniform}, $\bigcap_nR_n=\Lambda_\infty$, and the dominated convergence theorem,
\begin{equation}\label{eq:exterior-column-limit}
\sum_{y\in R_n\setminus \Lambda_\infty}|S^{A_n}(E;y,x)|
\lesssim\lambda\sum_y\one_{R_n\setminus \Lambda_\infty}(y)\la y-x\ra^{-r}\xrightarrow[n\to\infty]{}0.
\end{equation}
Since $w\ge1$, \eqref{eq:lift-weighted-limit} gives
\begin{equation}\label{eq:lift-l2-limit}
\ell_x^{A_n}(E)^*\longrightarrow\ell_x^*\quad\text{in }\ell^2.
\end{equation}
By \eqref{eq:lift}, since $G_{H_{A_n}}(E)\ell^2(A_n)\subseteq D(H_{A_n})$, we have
\[
\ell_x^{A_n}(E)^*\in D(H),\qquad
(H-E)\ell_x^{A_n}(E)^*=\iota_{R_n}S^{A_n}(E)e_x.
\]
Hence, by \eqref{eq:core-operator-limit}--\eqref{eq:exterior-column-limit},
\begin{equation}\label{eq:lift-image-limit}
\begin{aligned}
&\|(H-E)\ell_x^{A_n}(E)^*-\iota_{\Lambda_\infty}S_{\Lambda_\infty}e_x\|_2^2\\
&=\sum_{y\in \Lambda_\infty}|S^{A_n}(E;y,x)-S_{\Lambda_\infty}(y,x)|^2
+\sum_{y\in R_n\setminus \Lambda_\infty}|S^{A_n}(E;y,x)|^2\\
&\le\sum_{y\in \Lambda_\infty}|S^{A_n}(E;y,x)-S_{\Lambda_\infty}(y,x)|^2
+\left(\sum_{y\in R_n\setminus \Lambda_\infty}|S^{A_n}(E;y,x)|\right)^2\xrightarrow[n\to\infty]{}0.
\end{aligned}
\end{equation}
Since $H-E$ is a closed operator, \eqref{eq:lift-l2-limit} and \eqref{eq:lift-image-limit} imply
\[
\ell_x^*\in D(H),\qquad
(H-E)\ell_x^*=\iota_{\Lambda_\infty}S_{\Lambda_\infty}e_x.
\]

Set
\[
Lv:=\sum_{x\in\Lambda_\infty}v(x)\ell_x^*,\qquad v\in\ell^2(\Lambda_\infty).
\]
Since $\Lambda_\infty$ is finite, $Lv\in D(H)\cap\ell^1(w)$. Moreover, by \eqref{eq:lift} and \eqref{eq:lift-weighted-limit},
\[
\ell_x^*(y)=\lim_{n\to\infty}\overline{\ell_x^{A_n}(E;y)}=\delta_{xy},
\qquad x,y\in\Lambda_\infty.
\]
Hence
\[
(Lv)|_{\Lambda_\infty}=v,
\]
so $L$ is injective. Moreover,
\[
(H-E)Lv
=\sum_{x\in\Lambda_\infty}v(x)\iota_{\Lambda_\infty}S_{\Lambda_\infty}e_x
=\iota_{\Lambda_\infty}S_{\Lambda_\infty}v.
\]
\end{proof}

\begin{lemma}\label{lem:zeroinverse}
Let $H$ be self-adjoint on a Hilbert space $\mathcal H$, and let $\varphi\in\mathcal H$. Then
\begin{equation}\label{eq:zeroinverse}
\mu_{H,\varphi}\!\left(\left\{E\in\bbR:\exists g\in D(H),\ (H-E)g=\varphi\right\}\right)=0.
\end{equation}
\end{lemma}
\begin{proof}
Set
\[
F_N:=\left\{E\in\bbR:\int|\xi-E|^{-2}\,d\mu_{H,\varphi}(\xi)\le N\right\},\qquad N\in\mathbb N.
\]
For $E\in F_N$ and $h>0$,
\[
\mu_{H,\varphi}([E-h,E+h])
\le h^2\int_{[E-h,E+h]}|\xi-E|^{-2}\,d\mu_{H,\varphi}(\xi)
\le h^2\int_{\bbR}|\xi-E|^{-2}\,d\mu_{H,\varphi}(\xi)\le Nh^2.
\]
Fix $q\in\mathbb N$. Choose intervals $J_1,\ldots,J_M\subseteq\bbR$ such that
\[
[-q,q]\subseteq\bigcup_{j=1}^M J_j,\qquad |J_j|\le h,\qquad M\le2q/h+2,
\]
and choose $E_j\in J_j\cap F_N$ whenever $J_j\cap F_N\ne\varnothing$. Then
\[
F_N\cap[-q,q]\subseteq\bigcup_{\substack{1\le j\le M\\J_j\cap F_N\ne\varnothing}}[E_j-h,E_j+h],
\]
and
\[
\begin{aligned}
\mu_{H,\varphi}(F_N\cap[-q,q])
&\le\sum_{\substack{1\le j\le M\\J_j\cap F_N\ne\varnothing}}\mu_{H,\varphi}([E_j-h,E_j+h])\\
&\le Nh^2(2q/h+2)=2Nqh+2Nh^2\xrightarrow[h\downarrow0]{}0.
\end{aligned}
\]
Consequently,
\begin{equation}\label{eq:inverse-square-null}
\begin{aligned}
&\mu_{H,\varphi}\!\left(\left\{E:\int|\xi-E|^{-2}\,d\mu_{H,\varphi}(\xi)<\infty\right\}\right)\\
&\quad=\mu_{H,\varphi}\!\left(\bigcup_{N,q\in\mathbb N}(F_N\cap[-q,q])\right)
\le\sum_{N,q\in\mathbb N}\mu_{H,\varphi}(F_N\cap[-q,q])=0.
\end{aligned}
\end{equation}
If $g\in D(H)$ and $(H-E)g=\varphi$, then, for every Borel set $J\subseteq\bbR$, the spectral theorem gives
\[
\mu_{H,\varphi}(J)
=\|\one_J(H)(H-E)g\|_2^2
=\int_J|\xi-E|^2\,d\mu_{H,g}(\xi).
\]
In particular, $\mu_{H,\varphi}(\{E\})=0$. Hence
\begin{equation}\label{eq:inverse-moment-finite}
\begin{aligned}
\int_{\bbR}|\xi-E|^{-2}\,d\mu_{H,\varphi}(\xi)
&=\int_{\bbR\setminus\{E\}}|\xi-E|^{-2}|\xi-E|^2\,d\mu_{H,g}(\xi)\\
&=\mu_{H,g}(\bbR\setminus\{E\})\\
&=\|(1-\one_{\{E\}}(H))g\|_2^2\le\|g\|_2^2<\infty.
\end{aligned}
\end{equation}
By \eqref{eq:inverse-square-null} and \eqref{eq:inverse-moment-finite},
\[
\begin{aligned}
&\mu_{H,\varphi}\!\left(\{E\in\bbR:\exists g\in D(H),\ (H-E)g=\varphi\}\right)\\
&\quad\le\mu_{H,\varphi}\!\left(\left\{E\in\bbR:
\int_{\bbR}|\xi-E|^{-2}\,d\mu_{H,\varphi}(\xi)<\infty\right\}\right)=0.
\end{aligned}
\]
\end{proof}

\begin{proof}[Proofs of Theorems~\ref{thm:super} and~\ref{thm:critical}]
For Theorem~\ref{thm:super}, choose $a',a,\alpha$ as in \eqref{eq:superparams} and set $w(x)=\la x\ra^\sigma$. Take $L_0$ sufficiently large for Proposition~\ref{prop:tails}, and then take $\lambda>0$ sufficiently small for Proposition~\ref{prop:detinduction}. For Theorem~\ref{thm:critical}, choose $a$ as in \eqref{eq:critparams} and set $w(x)=[1+\log(1+|x|)]^\sigma$. Take $n_0$ sufficiently large for Proposition~\ref{prop:tails}, and then take $\lambda>0$ sufficiently small for Proposition~\ref{prop:detinduction}. 

Fix $o\in\bbZ^d$ and a bounded interval $I$. For $\Prob$-almost every $\omega$ and $\nu_{\omega,o}$-almost every $E\in I$, Proposition~\ref{prop:stabilization} and Lemma~\ref{lem:limitlift} give a finite set $\Lambda_\infty\ni o$, a self-adjoint matrix $S_{\Lambda_\infty}$, and a linear map $L:\ell^2(\Lambda_\infty)\to D(H)\cap\ell^1(w)$ satisfying \eqref{eq:limitlift}.

Since $S_{\Lambda_\infty}$ is self-adjoint, $\Ran S_{\Lambda_\infty}=(\ker S_{\Lambda_\infty})^\perp$. If $e_o\notin\Ran S_{\Lambda_\infty}$, set $v:=\one_{\{0\}}(S_{\Lambda_\infty})e_o$. Then $v\ne0$, $S_{\Lambda_\infty}v=0$, and
\[
v(o)=\langle e_o,\one_{\{0\}}(S_{\Lambda_\infty})e_o\rangle
=\|\one_{\{0\}}(S_{\Lambda_\infty})e_o\|_2^2>0.
\]
By \eqref{eq:limitlift},
\begin{equation}\label{eq:constructed-eigenvector}
(H-E)Lv=0,\qquad (Lv)(o)=v(o)>0,\qquad Lv\in\ell^1(w).
\end{equation}
It follows that
\begin{equation}\label{eq:nonrange-eigenvalue}
e_o\notin\Ran S_{\Lambda_\infty}\quad\Longrightarrow\quad E\in\sigma_{\pp}(H).
\end{equation}
If $e_o\in\Ran S_{\Lambda_\infty}$, choose $v\in\ell^2(\Lambda_\infty)$ with $S_{\Lambda_\infty}v=e_o$. Then
\[
g:=Lv\in D(H),\qquad
(H-E)g=\iota_{\Lambda_\infty}S_{\Lambda_\infty}v=\iota_{\Lambda_\infty}e_o=e_o.
\]
Lemma~\ref{lem:zeroinverse} gives
\begin{equation}\label{eq:range-root-null}
\nu_{\omega,o}\!\left(\{E:\exists g\in D(H),\ (H-E)g=e_o\}\right)=0.
\end{equation}
By \eqref{eq:nonrange-eigenvalue} and \eqref{eq:range-root-null},
\[
\nu_{\omega,o}\bigl(I\setminus\sigma_{\pp}(H)\bigr)=0.
\]
Taking the countable intersection of these events of probability one over $o\in\bbZ^d$ and $I=[-q,q]$, $q\in\mathbb N$, gives the conclusion simultaneously for all $o$ and $q$. Thus $H_{\lambda,\omega}$ has pure point spectrum.

We now prove that every eigenvalue is simple. For fixed $(V_x)_{x\ne o}$, the point spectrum of $H^{(o)}$ is countable. Moreover,
\begin{equation}\label{eq:point-spectrum-measurable}
\begin{aligned}
\sigma_{\pp}(H^{(o)})&=\bigcup_{x\ne o}\{\xi:\mu_{H^{(o)},e_x}(\{\xi\})>0\},\\
\mu_{H^{(o)},e_x}(\{\xi\})&=\lim_{m\to\infty}\mu_{H^{(o)},e_x}([\xi-m^{-1},\xi+m^{-1}]).
\end{aligned}
\end{equation}
By \eqref{eq:point-spectrum-measurable}, $\omega\mapsto\nu_{\omega,o}(\sigma_{\pp}(H^{(o)}(\omega)))$ is measurable. By Lemma~\ref{lem:average}, for each $\xi\in\bbR$,
\[
0\le\int_{\bbR}\nu_{o,t,H^{(o)}}(\{\xi\})\,d\mu(t)
\le\int_{\bbR}\nu_{o,t,H^{(o)}}([\xi-h,\xi+h])\,d\mu(t)
\lesssim\Phi(2h)\xrightarrow[h\downarrow0]{}0.
\]
Consequently,
\begin{equation}\label{eq:averaged-atom-zero}
\int_{\bbR}\nu_{o,t,H^{(o)}}(\{\xi\})\,d\mu(t)=0,\qquad \xi\in\bbR.
\end{equation}
By the monotone convergence theorem and \eqref{eq:averaged-atom-zero},
\[
\E[\nu_{\omega,o}(\sigma_{\pp}(H^{(o)}))\mid\mathcal F_o]
=\int_{\bbR}\nu_{o,t,H^{(o)}}(\sigma_{\pp}(H^{(o)}))\,d\mu(t)
=\sum_{\xi\in\sigma_{\pp}(H^{(o)})}\int_{\bbR}\nu_{o,t,H^{(o)}}(\{\xi\})\,d\mu(t)=0.
\]
It follows that
\begin{equation}\label{eq:cavityatoms}
\nu_{\omega,o}(\sigma_{\pp}(H^{(o)}))=0\qquad\Prob\text{-almost surely}.
\end{equation}
If $\dim\ker(H-E)\ge2$ and $\nu_{\omega,o}(\{E\})>0$, there is $\psi\ne0$ such that
\[
(H-E)\psi=0,\qquad\psi(o)=0,\qquad
\psi|_{o^c}\in D(H^{(o)})\setminus\{0\},\qquad
(H^{(o)}-E)\psi|_{o^c}=0.
\]
Thus $E\in\sigma_{\pp}(H^{(o)})$, and \eqref{eq:cavityatoms} gives the contradiction
\[
0<\nu_{\omega,o}(\{E\})\le\nu_{\omega,o}(\sigma_{\pp}(H^{(o)}))=0.
\]
Thus, taking the countable intersection of these events of probability one over $o\in\bbZ^d$ proves that every eigenvalue is simple. For each eigenvalue $E$, some $o$ has $\nu_{\omega,o}(\{E\})>0$, so \eqref{eq:constructed-eigenvector} applies by \eqref{eq:range-root-null}. By \eqref{eq:constructed-eigenvector} and simplicity, every eigenvector belongs to $\ell^1(w)$.
\end{proof}

\section{Spectral averaging}\label{app:averaging}
\begin{proof}[Proof of Lemma~\ref{lem:average}]
For $z=E+i\xi$, $\xi>0$, set $\gamma(z):=z+b^*(A-z)^{-1}b$.
The Schur complement formula gives
\[
\la e_0,(K_t-z)^{-1}e_0\ra
=\bigl(t-z-b^*(A-z)^{-1}b\bigr)^{-1}=(t-\gamma(z))^{-1}.
\]
Since $A$ is self-adjoint,
\begin{equation}\label{eq:gamma-imaginary}
\begin{aligned}
\im\gamma(z)
&=\xi+\left\langle b,\frac{(A-z)^{-1}-(A-\bar z)^{-1}}{2i}\,b\right\rangle\\
&=\xi+\xi\langle b,(A-\bar z)^{-1}(A-z)^{-1}b\rangle
=\xi+\xi\|(A-z)^{-1}b\|^2\ge\xi.
\end{aligned}
\end{equation}
Writing $u=\operatorname{Re}\gamma(E+i\xi)$ and $s=\im\gamma(E+i\xi)$, we have
\begin{equation}\label{eq:poisson-kernel-identity}
\im\frac1{t-\gamma(E+i\xi)}=\frac{s}{(t-u)^2+s^2}.
\end{equation}
The spectral theorem yields
\begin{equation}\label{eq:spectral-poisson-lower}
\begin{aligned}
\im\la e_0,(K_t-E-i\xi)^{-1}e_0\ra
&=\int_{\bbR}\frac{\xi}{(\zeta-E)^2+\xi^2}\,d\nu_t(\zeta)\\
&\ge\int_{E-\xi}^{E+\xi}\frac{\xi}{2\xi^2}\,d\nu_t(\zeta)
=\frac1{2\xi}\nu_t([E-\xi,E+\xi]).
\end{aligned}
\end{equation}

\smallskip
\noindent\textit{Case 1: Assume \eqref{eq:holder}.}
Choose $h_0>0$ such that \eqref{eq:holder} holds for $0<h<h_0$. For $h\ge h_0$, $S_\mu(h)\le1\le h_0^{-\rho}h^\rho$. Hence \eqref{eq:holder} gives
\begin{equation}\label{eq:holder-global}
S_\mu(h)\lesssim h^\rho,\qquad h>0.
\end{equation}
For $u\in\bbR$ and $s>0$, decompose
\[
\bbR=\{t:|t-u|\le s\}\sqcup\bigsqcup_{k=1}^\infty
\{t:2^{k-1}s<|t-u|\le2^ks\}.
\]
By \eqref{eq:holder-global},
\begin{equation}\label{eq:poisson}
\begin{aligned}
\int_{\bbR}\frac{s}{(t-u)^2+s^2}\,d\mu(t)
&\le\frac{S_\mu(2s)}s+
\sum_{k=1}^\infty\frac{sS_\mu(2^{k+1}s)}{(2^{k-1}s)^2}\\
&\lesssim\frac{(2s)^\rho}s+
\sum_{k=1}^\infty\frac{s(2^{k+1}s)^\rho}{(2^{k-1}s)^2}\\
&\lesssim s^{\rho-1}\left(1+\sum_{k=1}^\infty2^{k(\rho-2)}\right)
\lesssim s^{\rho-1}.
\end{aligned}
\end{equation}
By \eqref{eq:gamma-imaginary}, \eqref{eq:poisson-kernel-identity}, and \eqref{eq:poisson}, and since $\rho\le1$, we have
\[
\begin{aligned}
\int_{\bbR}\im\la e_0,(K_t-E-i\xi)^{-1}e_0\ra\,d\mu(t)
&=\int_{\bbR}\im\frac1{t-u-is}\,d\mu(t)\\
&=\int_{\bbR}\frac{s}{(t-u)^2+s^2}\,d\mu(t)
\lesssim s^{\rho-1}\le \xi^{\rho-1}.
\end{aligned}
\]
Combining this with \eqref{eq:spectral-poisson-lower},
\[
\int_{\bbR}\nu_t([E-\xi,E+\xi])\,d\mu(t)
\le2\xi\int_{\bbR}\im\la e_0,(K_t-E-i\xi)^{-1}e_0\ra\,d\mu(t)
\lesssim \xi^\rho.
\]
For a nondegenerate interval $J$, take $E$ to be its midpoint and $\xi=|J|/2$. This proves \eqref{eq:average}.

\smallskip
\noindent\textit{Case 2: Assume \eqref{eq:logholder}.}
Choose $h_0\in(0,1)$ such that \eqref{eq:logholder} holds for $0<h<h_0$. Fix $\varepsilon\in(0,h_0/4)$ and take $0<s<\min\{2^{-6},\varepsilon^2\}$. Set
\[
N:=\max\{k\in\mathbb N_0:2^ks\le\sqrt{s}\}.
\]
For $0\le k\le N$,
\[
\begin{aligned}
2^{k+1}s&\le2\sqrt{s}<2\varepsilon<h_0,\\
\log\frac1{2^{k+1}s}
&\ge\log\frac1{2\sqrt{s}}
=\frac12\log\frac1s-\log2
\ge\frac13\log\frac1s.
\end{aligned}
\]
Consequently, by \eqref{eq:logholder},
\begin{equation}\label{eq:poisson-near}
\begin{aligned}
&\int_{|t-u|\le2^Ns}\frac{s}{(t-u)^2+s^2}\,d\mu(t)\\
&\le\frac{S_\mu(2s)}s+
\sum_{k=1}^N\frac{sS_\mu(2^{k+1}s)}{(2^{k-1}s)^2}\\
&\lesssim\frac{(2s)^\rho}{s[\log(1/s)]^\beta}
+\sum_{k=1}^N\frac{s(2^{k+1}s)^\rho}{(2^{k-1}s)^2[\log(1/s)]^\beta}\\
&\lesssim s^{\rho-1}[\log(1/s)]^{-\beta}
\left(1+\sum_{k=1}^N2^{k(\rho-2)}\right)
\lesssim s^{\rho-1}[\log(1/s)]^{-\beta}.
\end{aligned}
\end{equation}

By \eqref{eq:logholder}, $S_\mu(h)\lesssim h^\rho$ for $0<h<h_0$. The argument for \eqref{eq:holder-global} therefore gives $S_\mu(h)\lesssim h^\rho$ for all $h>0$.
By the definition of $N$, $\sqrt{s}/2<2^Ns\le\sqrt{s}<\varepsilon$, and
\[
\{t:|t-u|>2^Ns\}
=\{t:2^Ns<|t-u|<\varepsilon\}\sqcup\{t:|t-u|\ge \varepsilon\}.
\]
Thus
\begin{equation}\label{eq:poisson-far}
\begin{aligned}
&\int_{|t-u|>2^Ns}\frac{s}{(t-u)^2+s^2}\,d\mu(t)\\
&\le\sum_{\substack{k\ge N+1\\2^{k-1}s<\varepsilon}}
\frac{sS_\mu(2^{k+1}s)}{(2^{k-1}s)^2}
+\frac{s}{\varepsilon^2}\mu(\bbR)\\
&\lesssim s\sum_{\substack{k\ge N+1\\2^{k-1}s<\varepsilon}}
(2^{k-1}s)^{\rho-2}+\frac{s}{\varepsilon^2}\\
&\lesssim s(2^Ns)^{\rho-2}\sum_{j=0}^\infty2^{j(\rho-2)}+s\\
&\lesssim s\left(\frac{\sqrt{s}}2\right)^{\rho-2}+s
\lesssim s^{\rho/2}+s.
\end{aligned}
\end{equation}
Moreover,
\begin{equation}\label{eq:poisson-tail-limit}
\frac{s^{\rho/2}+s}{s^{\rho-1}[\log(1/s)]^{-\beta}}
=(s^{1-\rho/2}+s^{2-\rho})[\log(1/s)]^\beta\longrightarrow0
\quad(s\downarrow0).
\end{equation}
Combining \eqref{eq:poisson-near}, \eqref{eq:poisson-far}, and \eqref{eq:poisson-tail-limit}, we obtain
\begin{equation}\label{eq:logpoisson}
\int_{\bbR}\frac{s}{(t-u)^2+s^2}\,d\mu(t)
\lesssim s^{\rho-1}[\log(1/s)]^{-\beta}
\end{equation}
for sufficiently small $s>0$, uniformly in $u$.
Since $0<\rho<1$, for $0<s<\exp(-\beta/(1-\rho))$, we have
\begin{equation}\label{eq:logpoisson-monotone}
\frac{d}{ds}\bigl(s^{\rho-1}[\log(1/s)]^{-\beta}\bigr)
=s^{\rho-2}[\log(1/s)]^{-\beta}
\left(\rho-1+\frac{\beta}{\log(1/s)}\right)<0.
\end{equation}
Choose $s_0>0$ so that \eqref{eq:logpoisson} and \eqref{eq:logpoisson-monotone} hold for $0<s<s_0$.
Since $\xi^{\rho-1}[\log(1/\xi)]^{-\beta}\to\infty$ as $\xi\downarrow0$, for all sufficiently small $0<\xi<s_0$,
\begin{equation}\label{eq:xi-smallness}
s_0^{-1}\le \xi^{\rho-1}[\log(1/\xi)]^{-\beta}.
\end{equation}
By \eqref{eq:logpoisson}, \eqref{eq:logpoisson-monotone}, and \eqref{eq:xi-smallness}, for $s\ge\xi$,
\begin{equation}\label{eq:logpoisson-uniform}
\int_{\bbR}\frac{s}{(t-u)^2+s^2}\,d\mu(t)
\le\begin{cases}
Cs^{\rho-1}[\log(1/s)]^{-\beta}
\lesssim \xi^{\rho-1}[\log(1/\xi)]^{-\beta},&s<s_0,\\[2mm]
s^{-1}\le s_0^{-1}\le \xi^{\rho-1}[\log(1/\xi)]^{-\beta},&s\ge s_0.
\end{cases}
\end{equation}
Set $u=\operatorname{Re}\gamma(E+i\xi)$ and $s=\im\gamma(E+i\xi)\ge\xi$ by \eqref{eq:gamma-imaginary}. By \eqref{eq:poisson-kernel-identity} and \eqref{eq:logpoisson-uniform}, for sufficiently small $\xi>0$ we obtain
\[
\int_{\bbR}\im\la e_0,(K_t-E-i\xi)^{-1}e_0\ra\,d\mu(t)
=\int_{\bbR}\frac{s}{(t-u)^2+s^2}\,d\mu(t)
\lesssim \xi^{\rho-1}[\log(1/\xi)]^{-\beta}.
\]
By \eqref{eq:spectral-poisson-lower},
\[
\begin{aligned}
\int_{\bbR}\nu_t([E-\xi,E+\xi])\,d\mu(t)
&\le2\xi\int_{\bbR}\im\la e_0,(K_t-E-i\xi)^{-1}e_0\ra\,d\mu(t)\\
&\lesssim \xi\cdot\xi^{\rho-1}[\log(1/\xi)]^{-\beta}
=\xi^\rho[\log(1/\xi)]^{-\beta}.
\end{aligned}
\]
Taking $E$ and $\xi$ as in Case~1 proves \eqref{eq:logaverage} for sufficiently short nondegenerate intervals $J$.

For a singleton $J=\{E\}$, set $J_n=[E-1/n,E+1/n]$. In either case, the dominated convergence theorem gives
\[
\int_{\bbR}\nu_t(\{E\})\,d\mu(t)
=\lim_{n\to\infty}\int_{\bbR}\nu_t(J_n)\,d\mu(t)=0.
\]
Replacing $t$ by $t+c$ in \eqref{eq:poisson-kernel-identity} changes $u$ to $u-c$, so the constants are independent of $c$.
\end{proof}

Let $B$ be a finite set with $|B|=m$, $x\in B$, and let $M$ be a self-adjoint matrix on $\ell^2(B)$. Set
\[
M_t:=M+t|e_x\rangle\langle e_x|,\qquad t\in\bbR.
\]
\begin{corollary}\label{cor:gate}
Let $p,C_0>0$ be arbitrary.

\noindent (i) Under \eqref{eq:holder},
\begin{equation}\label{eq:gategeneralpoly}
\int_{\bbR}\langle e_x,\one_{[-C_0\delta m^p,C_0\delta m^p]}(M_t)e_x\rangle\,d\mu(t)
\lesssim \delta^\rho m^{p\rho},\qquad\delta>0.
\end{equation}
\noindent (ii) Under \eqref{eq:logholder}, there exists $\delta_0>0$, depending only on $p,C_0$ and the concentration bound in \eqref{eq:logholder}, such that
\begin{equation}\label{eq:gategenerallog}
\int_{\bbR}\langle e_x,\one_{[-C_0\delta m^p,C_0\delta m^p]}(M_t)e_x\rangle\,d\mu(t)
\lesssim \delta^\rho[\log(1/\delta)]^{-\beta}m^{p\rho+1},\qquad0<\delta<\delta_0.
\end{equation}
\end{corollary}
\begin{proof}
\noindent\textit{Case 1: Assume \eqref{eq:holder}.}
By \eqref{eq:average},
\[
\int_{\bbR}\langle e_x,\one_{[-C_0\delta m^p,C_0\delta m^p]}(M_t)e_x\rangle\,d\mu(t)
\lesssim (2C_0\delta m^p)^\rho\lesssim \delta^\rho m^{p\rho},
\]
which proves \eqref{eq:gategeneralpoly}.

\smallskip
\noindent\textit{Case 2: Assume \eqref{eq:logholder}.}
Set $q:=\log(1/\delta)$. If $m^p\le\delta^{-1/2}$, then, for sufficiently small $\delta$,
\[
2C_0\delta m^p\le2C_0\delta^{1/2},\qquad
\log\frac1{2C_0\delta m^p}\ge\frac q2-\log(2C_0)\ge\frac q3.
\]
Hence \eqref{eq:logaverage} gives
\[
\int_{\bbR}\langle e_x,\one_{[-C_0\delta m^p,C_0\delta m^p]}(M_t)e_x\rangle\,d\mu(t)
\lesssim \delta^\rho m^{p\rho}q^{-\beta}
\lesssim \delta^\rho q^{-\beta}m^{p\rho+1}.
\]
If $m^p>\delta^{-1/2}$, then
\[
q^\beta\lesssim \exp\left(\frac q{2p}\right)<m.
\]
Since \eqref{eq:logholder} implies \eqref{eq:holder}, applying \eqref{eq:gategeneralpoly} gives
\[
\int_{\bbR}\langle e_x,\one_{[-C_0\delta m^p,C_0\delta m^p]}(M_t)e_x\rangle\,d\mu(t)
\lesssim \delta^\rho m^{p\rho}
= \delta^\rho q^{-\beta}m^{p\rho}q^\beta
\lesssim \delta^\rho q^{-\beta}m^{p\rho+1}.
\]
This proves \eqref{eq:gategenerallog}.
\end{proof}

\section{Schur complement estimates and multiscale construction}\label{app:deterministic}\label{sec:det}
\subsection{Schur complement estimates}
For $L\ge1$, define
\[
k_L(x,y):=(L+|x-y|)^{-r},\qquad x,y\in\bbZ^d.
\]

\begin{lemma}\label{lem:packing}
Let $r>d$, $L\ge1$, and $\sigma\ge0$, and let $\{z_i\}_{i\in\mathcal I}\subseteq\bbZ^d$ satisfy
\[
\dist(z_i,z_j)\ge L,\qquad i,j\in\mathcal I,\quad i\ne j.
\]
Then
\begin{align}
\sup_x\sum_{i\in\mathcal I} k_L(x,z_i)&\lesssim L^{-r},\label{eq:packing}\\
\sum_{i\in\mathcal I} k_L(x,z_i)k_L(z_i,y)&\lesssim L^{-r}k_L(x,y).\label{eq:convolution}
\end{align}
\begin{align}
\sup_x\sum_{i\in\mathcal I}(L+|x-z_i|)^{\sigma-r}&\lesssim L^{\sigma-r},\qquad r-\sigma>d,\label{eq:packpoly}\\
\sup_x\sum_{i\in\mathcal I} k_L(x,z_i)[1+\log(L+|x-z_i|)]^\sigma
&\lesssim L^{-r}(1+\log L)^\sigma.\label{eq:packlog}
\end{align}
The implicit constants depend only on $d,r,\sigma$.
\end{lemma}
\begin{proof}
For $x\in\bbZ^d$, set
\[
\mathcal I_0(x):=\{i\in\mathcal I:\dist(x,z_i)\le L\},
\qquad
\mathcal I_k(x):=\{i\in\mathcal I:2^{k-1}L<\dist(x,z_i)\le2^kL\},\quad k\ge1.
\]
Since $\dist(z_i,z_j)\ge L$ for $i\ne j$,
\[
\#\{i\in\mathcal I:\dist(x,z_i)\le2^kL\}
\lesssim 2^{kd},\qquad k\ge0.
\]
Consequently, for $k\ge0$,
\[
\#\mathcal I_k(x)\lesssim2^{kd},\qquad
k_L(x,z_i)\lesssim L^{-r}2^{-kr}\quad(i\in\mathcal I_k(x)).
\]
Since $r>d$,
\begin{equation*}
\sup_x\sum_{i\in\mathcal I} k_L(x,z_i)
=\sup_x\sum_{k=0}^\infty\sum_{i\in\mathcal I_k(x)}k_L(x,z_i)
\lesssim L^{-r}\sum_{k=0}^\infty2^{kd}2^{-kr}\lesssim L^{-r}.
\end{equation*}
For every $i\in\mathcal I$, either $|x-z_i|\ge|x-y|/2$ or $|z_i-y|\ge|x-y|/2$. Hence
\[
\sum_{i\in\mathcal I} k_L(x,z_i)k_L(z_i,y)
\lesssim k_L(x,y)\sum_{i\in\mathcal I}\bigl(k_L(x,z_i)+k_L(z_i,y)\bigr)
\lesssim L^{-r}k_L(x,y).
\]
Similarly,
\begin{align*}
\sup_x\sum_{i\in\mathcal I}(L+|x-z_i|)^{\sigma-r}
&\lesssim L^{\sigma-r}\sum_{k\ge0}2^{k(d+\sigma-r)}\lesssim L^{\sigma-r},\\
\sup_x\sum_{i\in\mathcal I} k_L(x,z_i)[1+\log(L+|x-z_i|)]^\sigma
&\lesssim L^{-r}(1+\log L)^\sigma
\sum_{k\ge0}2^{k(d-r)}(1+k)^\sigma\\
&\lesssim L^{-r}(1+\log L)^\sigma.
\end{align*}
\end{proof}

Let $r>d$ and $\kappa,\delta>0$. Recall that $p=2r+1$. Let $S\subseteq\bbZ^d$ and let $J$ be a self-adjoint operator on $\ell^2(S)$ satisfying
\[
|J(x,y)|\le\kappa\la x-y\ra^{-r},\qquad x,y\in S,\quad x\ne y,
\]
with domain
\[
D(J)=\left\{u\in\ell^2(S):\sum_{x\in S}|J(x,x)|^2|u(x)|^2<\infty\right\}.
\]
Let $\mathcal B$ be any collection of finite connected components of $S$ such that
\begin{equation}\label{eq:gap}
\dist(0,\sigma(J_B))\ge\delta |B|^p,\qquad B\in\mathcal B.
\end{equation}
Set $D:=\bigcup_{B\in\mathcal B}B$ and $R:=S\setminus D$.

\begin{lemma}\label{lem:block-coupling}
For distinct $B,B'\in\mathcal B$ and arbitrary $z_B\in B$, $z_{B'}\in B'$, 
\begin{equation}\label{eq:blockcompare}
\|J_{BB'}\|\lesssim \kappa |B|^{p/2}|B'|^{p/2}k_L(z_B,z_{B'}).
\end{equation}
For $B\in\mathcal B$, $z_B\in B$, and $x\in S$ with $\dist(x,B)>L$,
\begin{equation}\label{eq:singleton-blockcompare}
\|J_{xB}\|_2\lesssim \kappa|B|^{p/2}k_L(x,z_B).
\end{equation}
\end{lemma}
\begin{proof}
Since $B$ and $B'$ are distinct connected components of $G_L(S)$,
\[
\diam B\le(|B|-1)L,\qquad\dist(B,B')>L.
\]
For $u\in B$ and $v\in B'$,
\begin{align*}
L+|z_B-z_{B'}|
&\le L+|z_B-u|+|u-v|+|v-z_{B'}|\\
&\le(|B|+|B'|-1)L+|u-v|\\
&\le(|B|+|B'|)|u-v|\le2|B||B'||u-v|.
\end{align*}
Consequently,
\begin{align*}
\|J_{BB'}\|
&\le\left(\sum_{u\in B}\sum_{v\in B'}|J(u,v)|^2\right)^{1/2}\\*
&\lesssim \kappa|B|^r|B'|^rk_L(z_B,z_{B'})
\left(\sum_{u\in B}\sum_{v\in B'}1\right)^{1/2}\\*
&=\kappa|B|^{r+1/2}|B'|^{r+1/2}k_L(z_B,z_{B'})\\*
&=\kappa|B|^{p/2}|B'|^{p/2}k_L(z_B,z_{B'}),
\end{align*}
where $p=2r+1$.
The same calculation with $B'=\{x\}$ gives \eqref{eq:singleton-blockcompare}.
\end{proof}

Define
\[
J_{\mathrm{diag}}:=\bigoplus_{B\in\mathcal B}J_B,\quad W:=J_D-J_{\mathrm{diag}},\quad
U_0:=\operatorname{sgn}(J_{\mathrm{diag}}),\quad Q:=|J_{\mathrm{diag}}|^{-1/2}W|J_{\mathrm{diag}}|^{-1/2}.
\]
Since $r>d$, Schur's test gives that $W$ is bounded; hence $D(J_{\mathrm{diag}})=D(J_D)$.
\begin{lemma}\label{lem:schur-inverse}
There exists $c_*=c_*(d,r)>0$ such that, whenever $\kappa\delta^{-1}L^{-r}\le c_*$, the operator $J_D$ has a bounded inverse, and
\begin{equation}\label{eq:inverse}
\begin{aligned}
J_D^{-1}&=|J_{\mathrm{diag}}|^{-1/2}(U_0+Q)^{-1}|J_{\mathrm{diag}}|^{-1/2},\\
(U_0+Q)^{-1}&=\sum_{k=0}^{\infty}(-U_0Q)^kU_0.
\end{aligned}
\end{equation}
The series converges in operator norm.
\end{lemma}
\begin{proof}
By \eqref{eq:gap},
\[
\bigl\||J_B|^{-1/2}\bigr\|\le(\delta |B|^p)^{-1/2}.
\]
For each $B\in\mathcal B$, choose $z_B\in B$. For $B\ne B'$, \eqref{eq:blockcompare} gives
\begin{equation}\label{eq:q-block}
\|Q_{BB'}\|
\le (\delta|B|^p)^{-1/2}\,\|J_{BB'}\|\,(\delta|B'|^p)^{-1/2}
\lesssim \kappa\delta^{-1}k_L(z_B,z_{B'}).
\end{equation}
For $B=B'$, $Q_{BB}=0$. By Schur's test, \eqref{eq:q-block}, and \eqref{eq:packing}, we obtain
\begin{align*}
\|Q\|
&\le \left(\sup_{B\in\mathcal B}\sum_{B'\in\mathcal B}\|Q_{BB'}\|\right)^{1/2}
\left(\sup_{B'\in\mathcal B}\sum_{B\in\mathcal B}\|Q_{BB'}\|\right)^{1/2}\\
&\lesssim\kappa\delta^{-1}\sup_{B\in\mathcal B}\sum_{B'\in\mathcal B}k_L(z_B,z_{B'})
\lesssim\kappa\delta^{-1}L^{-r}.
\end{align*}
Choose $c_*=c_*(d,r)>0$ sufficiently small that $\|Q\|\le\tfrac12$ whenever $\kappa\delta^{-1}L^{-r}\le c_*$. Then $\|U_0Q\|=\|Q\|\le\tfrac12$.
Since $U_0^2=I$,
\[
U_0+Q=U_0(I+U_0Q).
\]
Thus the Neumann series converges in operator norm and gives
\[
(U_0+Q)^{-1}=(I+U_0Q)^{-1}U_0
=\sum_{k=0}^\infty(-U_0Q)^kU_0.
\]

Set
\[
G:=|J_{\mathrm{diag}}|^{-1/2}(U_0+Q)^{-1}|J_{\mathrm{diag}}|^{-1/2}.
\]
For $f\in\ell^2(D)$, let
\[
u:=(U_0+Q)^{-1}|J_{\mathrm{diag}}|^{-1/2}f,\qquad g:=|J_{\mathrm{diag}}|^{-1/2}u=Gf.
\]
For every $h\in D(J_{\mathrm{diag}})$, we have
\begin{align*}
\la J_{\mathrm{diag}}h,g\ra+\la h,Wg\ra
&=\la |J_{\mathrm{diag}}|^{1/2}h,U_0u\ra+\la |J_{\mathrm{diag}}|^{1/2}h,Qu\ra\\
&=\la |J_{\mathrm{diag}}|^{1/2}h,(U_0+Q)u\ra\\
&=\la |J_{\mathrm{diag}}|^{1/2}h,|J_{\mathrm{diag}}|^{-1/2}f\ra=\la h,f\ra.
\end{align*}
Thus
\[
\la J_{\mathrm{diag}}h,g\ra=\la h,f-Wg\ra,\qquad h\in D(J_{\mathrm{diag}}).
\]
Since $J_{\mathrm{diag}}$ is self-adjoint,
\[
g\in D(J_{\mathrm{diag}}^*)=D(J_{\mathrm{diag}})=D(J_D),\qquad J_{\mathrm{diag}}g=f-Wg.
\]
Consequently, $J_DGf=J_Dg=J_{\mathrm{diag}}g+Wg=f$. Thus $J_DG=I$, so $J_D$ is surjective. Since $J_D$ is self-adjoint,
\[
\ker J_D=(\operatorname{Ran}J_D)^\perp=\{0\}.
\]
Therefore $G=J_D^{-1}$, proving \eqref{eq:inverse}.
\end{proof}

\begin{lemma}\label{lem:schur}
If $\kappa\delta^{-1}L^{-r}\le c_*$ with $c_*>0$ sufficiently small, then
\begin{equation}\label{eq:correction}
|(J_{RD}J_D^{-1}J_{DR})(x,y)|\lesssim \kappa^2\delta^{-1}L^{-r}k_L(x,y),\qquad x,y\in R,
\end{equation}
\begin{equation}\label{eq:endpoint}
\|(J_{RD}J_D^{-1})(x,B)\|_2\lesssim \kappa\delta^{-1}|B|^{-p/2}k_L(x,z_B),
\qquad x\in R,\ B\in\mathcal B.
\end{equation}
\end{lemma}
\begin{proof}

By \eqref{eq:singleton-blockcompare} and \eqref{eq:gap},
\begin{equation}\label{eq:normalized-endpoint}
\|J_{xB}|J_B|^{-1/2}\|_2
=\||J_B|^{-1/2}J_{Bx}\|_2
\lesssim\kappa\delta^{-1/2}k_L(x,z_B).
\end{equation}
Repeated application of \eqref{eq:convolution} gives, for $l\ge0$,
\begin{equation}\label{eq:iterated-kernel}
\begin{aligned}
&\sum_{B_0,\ldots,B_l}k_L(x,z_{B_0})
\prod_{j=1}^l k_L(z_{B_{j-1}},z_{B_j})k_L(z_{B_l},y)\\
&\le(CL^{-r})^l\sum_{B_0}k_L(x,z_{B_0})k_L(z_{B_0},y)
\le(CL^{-r})^{l+1}k_L(x,y).
\end{aligned}
\end{equation}
By \eqref{eq:inverse},
\begin{equation}\label{eq:schur-series}
J_{RD}J_D^{-1}J_{DR}
=\sum_{l=0}^\infty J_{RD}|J_{\mathrm{diag}}|^{-1/2}(-U_0Q)^lU_0|J_{\mathrm{diag}}|^{-1/2}J_{DR}.
\end{equation}
Combining \eqref{eq:normalized-endpoint}, \eqref{eq:q-block}, and \eqref{eq:iterated-kernel}, with $\|\operatorname{sgn}(J_B)\|=1$, we obtain
\begin{equation}\label{eq:schur-series-term}
\begin{aligned}
&\left|\bigl[J_{RD}|J_{\mathrm{diag}}|^{-1/2}(-U_0Q)^lU_0|J_{\mathrm{diag}}|^{-1/2}J_{DR}\bigr](x,y)\right|\\
&\le\sum_{B_0,\ldots,B_l}
\|J_{xB_0}|J_{B_0}|^{-1/2}\|_2
\prod_{j=1}^l\|Q_{B_{j-1}B_j}\|
\||J_{B_l}|^{-1/2}J_{B_ly}\|_2\\
&\le C\kappa^2\delta^{-1}(C\kappa\delta^{-1})^l
\sum_{B_0,\ldots,B_l}k_L(x,z_{B_0})
\prod_{j=1}^l k_L(z_{B_{j-1}},z_{B_j})k_L(z_{B_l},y)\\
&\le C\kappa^2\delta^{-1}L^{-r}
(C\kappa\delta^{-1}L^{-r})^l k_L(x,y).
\end{aligned}
\end{equation}
By \eqref{eq:schur-series} and \eqref{eq:schur-series-term}, choosing $c_*$ so that $Cc_*\le1/2$, we obtain
\[
|(J_{RD}J_D^{-1}J_{DR})(x,y)|
\le C\kappa^2\delta^{-1}L^{-r}k_L(x,y)
\sum_{l=0}^\infty(C\kappa\delta^{-1}L^{-r})^l
\le 2C\kappa^2\delta^{-1}L^{-r}k_L(x,y).
\]
Applying the same argument to $J_{RD}J_D^{-1}$ gives
\[
\|(J_{RD}J_D^{-1})(x,B)\|_2\lesssim\kappa\delta^{-1}|B|^{-p/2}k_L(x,z_B),
\]
which proves \eqref{eq:endpoint}.
\end{proof}

\begin{lemma}\label{lem:weighted-row}
Let $\sigma\ge0$. Suppose that $\kappa\delta^{-1}L^{-r}\le c_*$ with $c_*>0$ sufficiently small.
\begin{enumerate}
\item[(i)] If $r-\sigma>d$, then
\begin{equation}\label{eq:row}
\sup_{x\in R}\sum_{u\in D}|(J_{RD}J_D^{-1})(x,u)|\la x-u\ra^\sigma
\lesssim \kappa\delta^{-1}L^{\sigma-r}.
\end{equation}
\item[(ii)] One has
\begin{equation}\label{eq:row-log}
\sup_{x\in R}\sum_{u\in D}|(J_{RD}J_D^{-1})(x,u)|[1+\log(1+|x-u|)]^\sigma
\lesssim \kappa\delta^{-1}L^{-r}(1+\log L)^\sigma.
\end{equation}
\end{enumerate}
\end{lemma}
\begin{proof}
For (i), Cauchy--Schwarz and \eqref{eq:endpoint} give
\begin{equation}\label{eq:poly-block-weight}
\begin{aligned}
&\sum_{u\in B}|(J_{RD}J_D^{-1})(x,u)|\la x-u\ra^\sigma\\
&\le\|(J_{RD}J_D^{-1})(x,B)\|_2\,|B|^{1/2}\sup_{u\in B}\la x-u\ra^\sigma\\
&\lesssim \kappa\delta^{-1}|B|^{(1-p)/2}
\big[(L+|x-z_B|)^\sigma+(|B|L)^\sigma\big]k_L(x,z_B).
\end{aligned}
\end{equation}
Since $p=2r+1$ and $r>\sigma$,
\begin{equation}\label{eq:block-power-bounds}
|B|^{(1-p)/2}=|B|^{-r}\le1,\qquad |B|^{\sigma-r}\le1.
\end{equation}
By \eqref{eq:poly-block-weight}, \eqref{eq:block-power-bounds}, \eqref{eq:packing}, and \eqref{eq:packpoly},
\begin{align*}
&\sup_{x\in R}\sum_{u\in D}|(J_{RD}J_D^{-1})(x,u)|\la x-u\ra^\sigma\\
&\lesssim \kappa\delta^{-1}\sup_{x\in R}\left[\sum_B(L+|x-z_B|)^{\sigma-r}
+L^\sigma\sum_Bk_L(x,z_B)\right]\\
&\lesssim \kappa\delta^{-1}\bigl[L^{\sigma-r}+L^\sigma L^{-r}\bigr]
\lesssim \kappa\delta^{-1}L^{\sigma-r}.
\end{align*}
For (ii), for $u\in B$,
\[
1+|x-u|\le1+|x-z_B|+(|B|-1)L\le2|B|(L+|x-z_B|),
\]
and hence
\begin{equation}\label{eq:log-block-weight}
\begin{aligned}
[1+\log(1+|x-u|)]^\sigma&\le[1+\log2+\log |B|+\log(L+|x-z_B|)]^\sigma\\
&\lesssim (1+\log |B|)^\sigma[1+\log(L+|x-z_B|)]^\sigma.
\end{aligned}
\end{equation}
By \eqref{eq:log-block-weight}, \eqref{eq:endpoint}, \eqref{eq:packlog}, and Cauchy--Schwarz, using $p=2r+1$ and $|B|^{-r}(1+\log |B|)^\sigma\lesssim1$, we obtain
\begin{align*}
&\sup_{x\in R}\sum_{u\in D}|(J_{RD}J_D^{-1})(x,u)|[1+\log(1+|x-u|)]^\sigma\\
&\le\sup_{x\in R}\sum_B |B|^{1/2}\|(J_{RD}J_D^{-1})(x,B)\|_2\sup_{u\in B}[1+\log(1+|x-u|)]^\sigma\\
&\lesssim \kappa\delta^{-1}\sup_{x\in R}\sum_B |B|^{(1-p)/2}(1+\log |B|)^\sigma
k_L(x,z_B)[1+\log(L+|x-z_B|)]^\sigma\\
&=\kappa\delta^{-1}\sup_{x\in R}\sum_B |B|^{-r}(1+\log |B|)^\sigma
k_L(x,z_B)[1+\log(L+|x-z_B|)]^\sigma\\
&\lesssim \kappa\delta^{-1}\sup_{x\in R}\sum_B k_L(x,z_B)[1+\log(L+|x-z_B|)]^\sigma\\
&\lesssim \kappa\delta^{-1}L^{-r}(1+\log L)^\sigma.
\end{align*}

\end{proof}

Let $H=V+\lambda T$ satisfy \eqref{eq:model} and \eqref{eq:hopping}. Fix $\delta_0>0$, a closed interval $I_0\subseteq\bbR$, and $D_0\subseteq\bbZ^d$ such that
\[
\inf_{t\in I_0}|V_x+\lambda T(x,x)-t|\ge2\delta_0,\qquad x\in D_0,
\]
Set $R:=\bbZ^d\setminus D_0$. Let $w$ be either of the two weights defined in Section~\ref{sec:prelim}. If $w(x)=\la x\ra^\sigma$, assume $r-\sigma>d$.
Recall that $G_{H_{D_0}}(t)=(H_{D_0}-t)^{-1}$ whenever $t\notin\sigma(H_{D_0})$.
\begin{lemma}\label{lem:initialization}
For sufficiently small $\lambda>0$, $G_{H_{D_0}}(t)$ exists for every $t\in I_0$, and
\begin{align}
&\sup_{t\in I_0}\|G_{H_{D_0}}(t)\|\le\delta_0^{-1},\label{eq:initial-inverse-bound}\\
&\sup_{t\in I_0}|[H_{RD_0}G_{H_{D_0}}(t)H_{D_0R}](x,y)|
\lesssim\lambda^2\delta_0^{-1}\la x-y\ra^{-r},\qquad x,y\in R,\label{eq:initial-correction-bound}\\
&\sup_{t\in I_0,\,x\in R}\sum_{u\in D_0}|[H_{RD_0}G_{H_{D_0}}(t)](x,u)|w(x-u)
\lesssim\lambda\delta_0^{-1}.\label{eq:initial-weighted-bound}
\end{align}
\end{lemma}
\begin{proof}
Set
\[
A_t:=\diag(V_x+\lambda T(x,x)-t:x\in D_0),\qquad
W_0:=\lambda T_{D_0}-\lambda\diag(T(x,x):x\in D_0).
\]
For every $t\in I_0$, we have $\|A_t^{-1}\|\le (2\delta_0)^{-1}$. By Schur's test and \eqref{eq:hopping}, $\|W_0\|\lesssim\lambda$. Hence, for sufficiently small $\lambda>0$,
\[
\sup_{t\in I_0}\|A_t^{-1}W_0\|\le\tfrac12.
\]
On $D(H_{D_0})=D(A_t)$,
\[
H_{D_0}-t=A_t+W_0=A_t(I+A_t^{-1}W_0).
\]
Thus
\begin{equation}\label{eq:initial-neumann}
G_{H_{D_0}}(t)=(I+A_t^{-1}W_0)^{-1}A_t^{-1}
=\sum_{l=0}^\infty(-A_t^{-1}W_0)^lA_t^{-1}.
\end{equation}
In particular,
\[
\|G_{H_{D_0}}(t)\|
=\left\|\sum_{l=0}^\infty(-A_t^{-1}W_0)^lA_t^{-1}\right\|
\le\frac{(2\delta_0)^{-1}}{1-\|A_t^{-1}W_0\|}
\le\delta_0^{-1}.
\]
For $r>d$,
\begin{equation}\label{eq:full-lattice-convolution}
\sum_{z\in\bbZ^d}\la x-z\ra^{-r}\la z-y\ra^{-r}
\lesssim \la x-y\ra^{-r}.
\end{equation}
Repeated application of \eqref{eq:full-lattice-convolution} gives, for $l\ge0$ and $z_0=x$, $z_{l+1}=y$,
\begin{equation}\label{eq:full-lattice-iterated}
\sum_{z_1,\ldots,z_l\in\bbZ^d}\prod_{j=0}^l\la z_j-z_{j+1}\ra^{-r}
\le C^l\la x-y\ra^{-r}.
\end{equation}
For sufficiently small $\lambda>0$, \eqref{eq:initial-neumann}, \eqref{eq:hopping}, and \eqref{eq:full-lattice-iterated} give
\begin{equation}\label{eq:initial-endpoint-bound}
\begin{aligned}
|[H_{RD_0}G_{H_{D_0}}(t)](x,u)|
&\le\sum_{l=0}^\infty|[H_{RD_0}(-A_t^{-1}W_0)^lA_t^{-1}](x,u)|\\
&\le\frac{\lambda C}{2\delta_0}\la x-u\ra^{-r}
\sum_{l=0}^\infty\left(\frac{C\lambda}{2\delta_0}\right)^l\\
&\lesssim\lambda\delta_0^{-1}\la x-u\ra^{-r}.
\end{aligned}
\end{equation}
By \eqref{eq:initial-endpoint-bound}, \eqref{eq:hopping}, and \eqref{eq:full-lattice-convolution},
\[
|[H_{RD_0}G_{H_{D_0}}(t)H_{D_0R}](x,y)|
\lesssim \lambda^2\delta_0^{-1}\sum_{u\in D_0}\la x-u\ra^{-r}\la u-y\ra^{-r}
\lesssim \lambda^2\delta_0^{-1}\la x-y\ra^{-r}.
\]
By \eqref{eq:initial-endpoint-bound},
\[
\sup_{x\in R}\sum_{u\in D_0}|[H_{RD_0}G_{H_{D_0}}(t)](x,u)|w(x-u)
\lesssim \lambda\delta_0^{-1}\sum_{z\in\bbZ^d}\la z\ra^{-r}w(z)
\lesssim \lambda\delta_0^{-1},
\]
since the series converges for $w(z)=\la z\ra^\sigma$ when $r-\sigma>d$, and for $w(z)=[1+\log(1+|z|)]^\sigma$ when $r>d$.
\end{proof}

\begin{lemma}\label{lem:physical-lifts}
\begin{enumerate}
\item[(i)] For $x\in R$,
\begin{equation}\label{eq:liftidentity}
\begin{gathered}
(\ell_x^A(t))^*\in D(H),\qquad \ell_x^A(t)|_R=e_x^*,\\
\ell_x^A(t)(H-t)=\bigl(S^A(t)(x,\cdot),0\bigr)\quad\text{on }D(H),
\end{gathered}
\end{equation}
where the row on the right is written in $\ell^2(R)\oplus\ell^2(A)$.
\item[(ii)] If $D\subseteq R$ and $0\notin\sigma(S_D^A(t))$, then
\[
0\notin\sigma(H_{A\cup D}-t),
\]
and, for $x\in R\setminus D$,
\begin{equation}\label{eq:liftrecursion}
\ell_x^{A\cup D}(t)=\ell_x^A(t)-\sum_{u\in D}\bigl[S^A_{R\setminus D,D}(t)(S_D^A(t))^{-1}\bigr](x,u)\ell_u^A(t).
\end{equation}
\end{enumerate}
\end{lemma}
\begin{proof}
(i) Since $G_{H_A}(t)\ell^2(A)\subseteq D(H_A)$ and $e_x\in D(H_R)$,
\[
(\ell_x^A(t))^*=(e_x,-G_{H_A}(t)H_{Ax})\in D(H_R)\oplus D(H_A)=D(H).
\]
On $D(H)$,
\[
\ell_x^A(t)(H-t)
=(H_{xR}-te_x^*-H_{xA}G_{H_A}(t)H_{AR},\ H_{xA}-H_{xA}G_{H_A}(t)(H_A-t))
=(S^A(t)(x,\cdot),0).
\]
The identity $\ell_x^A(t)|_R=e_x^*$ follows from \eqref{eq:lift}.

(ii) On $D(H_D)\oplus D(H_A)$,
\begin{equation}\label{eq:block-factorization}
H_{A\cup D}-t=
\begin{pmatrix}I&H_{DA}G_{H_A}(t)\\0&I\end{pmatrix}
\begin{pmatrix}S_D^A(t)&0\\0&H_A-t\end{pmatrix}
\begin{pmatrix}I&0\\G_{H_A}(t)H_{AD}&I\end{pmatrix}.
\end{equation}
All three factors have bounded inverses. Hence
\[
0\notin\sigma(H_{A\cup D}-t).
\]
For $x\in R\setminus D$, taking the inverse in \eqref{eq:block-factorization} gives
\begin{equation}\label{eq:lift-block-inverse}
\begin{aligned}
&H_{x,A\cup D}(H_{A\cup D}-t)^{-1}\\
&=\bigl(S^A_{xD}(t)(S_D^A(t))^{-1},\,
H_{xA}G_{H_A}(t)-S^A_{xD}(t)(S_D^A(t))^{-1}H_{DA}G_{H_A}(t)\bigr).
\end{aligned}
\end{equation}
By \eqref{eq:lift} and \eqref{eq:lift-block-inverse}, with respect to $\ell^2(R\setminus D)\oplus\ell^2(D)\oplus\ell^2(A)$,
\[
\begin{aligned}
\ell_x^{A\cup D}(t)
={}&\bigl(e_x^*,0,-H_{xA}G_{H_A}(t)\bigr)\\
&-\Bigl(0,\,S^A_{xD}(t)(S_D^A(t))^{-1},\,
-S^A_{xD}(t)(S_D^A(t))^{-1}H_{DA}G_{H_A}(t)\Bigr)\\
={}&\ell_x^A(t)-\sum_{u\in D}
\bigl[S^A_{R\setminus D,D}(t)(S_D^A(t))^{-1}\bigr](x,u)
\bigl(0,e_u^*,-H_{uA}G_{H_A}(t)\bigr)\\
={}&\ell_x^A(t)-\sum_{u\in D}
\bigl[S^A_{R\setminus D,D}(t)(S_D^A(t))^{-1}\bigr](x,u)\ell_u^A(t).
\end{aligned}
\]
The series converges in $\ell^2(\bbZ^d)$, since $\bigl[S^A_{R\setminus D,D}(t)(S_D^A(t))^{-1}\bigr](x,\cdot)\in\ell^2(D)$ and $\bigl(I_R,-H_{RA}G_{H_A}(t)\bigr)$ is bounded.
\end{proof}

\subsection{Proof of Proposition~\ref{prop:detinduction}}
\begin{proof}[Proof of Proposition~\ref{prop:detinduction}]
\emph{(i) and (ii).} Under \eqref{eq:superparams}, $a+\sigma<r$, whereas under \eqref{eq:critparams}, $a>1+\sigma$ and $\log L_n=j_n\log4$. Hence
\begin{equation}\label{eq:scale-summability}
\begin{cases}
\displaystyle\sum_{n\ge1}\bigl(L_n^{a-r}+L_n^{a+\sigma-r}\bigr)<\infty,
&\text{under \eqref{eq:superparams}},\\[2mm]
\displaystyle\sum_{n\ge1}\bigl(j_n^{-a}+j_n^{-a}(1+\log L_n)^\sigma\bigr)<\infty,
&\text{under \eqref{eq:critparams}}.
\end{cases}
\end{equation}
Choose $c_*>0$ sufficiently small that Lemmas~\ref{lem:schur-inverse}--\ref{lem:weighted-row} apply whenever $\kappa\delta^{-1}L^{-r}\le c_*$. We prove (i) and (ii) simultaneously by induction on $n$.

We first consider the case $n=0$. By Lemma~\ref{lem:initialization}, $H_{A_0}-t$ has a bounded inverse for every $t\in I_0$. By \eqref{eq:schurdef}, \eqref{eq:hopping}, and \eqref{eq:initial-correction-bound}, for $t\in I_0$ and $x,y\in R_0$ with $x\ne y$,
\[
\begin{aligned}
|S^{A_0}(t;x,y)|
&=\bigl|\lambda T(x,y)-[H_{R_0A_0}G_{H_{A_0}}(t)H_{A_0R_0}](x,y)\bigr|\\
&\lesssim (\lambda+\lambda^2\delta_0^{-1})\la x-y\ra^{-r}
\lesssim \lambda\la x-y\ra^{-r}.
\end{aligned}
\]
Here $\lambda$ is small enough that $\lambda\le\delta_0$. By \eqref{eq:lift} and \eqref{eq:initial-weighted-bound}, for a sufficiently large fixed constant $C^\ast>0$, we have
\[
\sup_{x\in R_0}\sum_y|\ell_x^{A_0}(t;y)|w(x-y)
=1+\sup_{x\in R_0}\sum_{y\in A_0}|[H_{xA_0}G_{H_{A_0}}(t)](y)|w(x-y)
\le1+C^\ast\lambda\delta_0^{-1}=:M_0.
\]
Choose $\kappa^{(0)}\lesssim\lambda$ so that $|S^{A_0}(t;x,y)|\le\kappa^{(0)}\la x-y\ra^{-r}$ for all $t\in I_0$ and distinct $x,y\in R_0$. For sufficiently small $\lambda>0$, $M_0<2$. This completes the case $n=0$.

For $k\ge1$, define $\kappa^{(k)}$ and $M_k$ recursively by
\begin{equation}\label{eq:induction-recursion}
\begin{aligned}
\kappa^{(k)}&:=\kappa^{(k-1)}\bigl(1+C^\ast\kappa^{(k-1)}\delta_k^{-1}L_k^{-r}\bigr),\\
M_k&:=
\begin{cases}
M_{k-1}\bigl(1+C^\ast\kappa^{(k-1)}\delta_k^{-1}L_k^{\sigma-r}\bigr),
&\text{under \eqref{eq:superparams}},\\
M_{k-1}\bigl(1+C^\ast\kappa^{(k-1)}\delta_k^{-1}L_k^{-r}(1+\log L_k)^\sigma\bigr),
&\text{under \eqref{eq:critparams}}.
\end{cases}
\end{aligned}
\end{equation}

Fix $n\ge1$. Assume inductively that, for every $0\le k\le n-1$ and $t\in I_k$,
\begin{equation}\label{eq:induction-hypothesis}
\begin{gathered}
0\notin\sigma(H_{A_k}-t),\\
|S^{A_k}(t;x,y)|\le\kappa^{(k)}\la x-y\ra^{-r},\qquad x,y\in R_k,\quad x\ne y,\\
\sup_{x\in R_k}\sum_y|\ell_x^{A_k}(t;y)|w(x-y)\le M_k,\\
\kappa^{(k)}\le2\kappa^{(0)},\qquad M_k\le2.
\end{gathered}
\end{equation}
We now establish these assertions at stage $n$. Fix $t\in I_n$. Since $I_n\subseteq I_{n-1}$, \eqref{eq:induction-hypothesis} applies at stage $n-1$. By \eqref{eq:scale-summability} and $\kappa^{(0)}\lesssim\lambda$, there exists $\lambda_0>0$, independent of $n$, such that for $0<\lambda<\lambda_0$ we have
\begin{equation}\label{eq:induction-smallness}
\kappa^{(n-1)}\delta_n^{-1}L_n^{-r}
\le2\kappa^{(0)}\sup_{k\ge1}\delta_k^{-1}L_k^{-r}\le c_*.
\end{equation}
For the application of Lemmas~\ref{lem:schur-inverse}--\ref{lem:weighted-row}, set
\[
J=S^{A_{n-1}}(t),\quad S=R_{n-1},\quad
\mathcal B=\mathcal P_n,\quad\kappa=\kappa^{(n-1)},\quad
\delta=\delta_n,\quad L=L_n.
\]
By \eqref{eq:induction-hypothesis}, $0\notin\sigma(H_{A_{n-1}}-t)$, and by Lemma~\ref{lem:schur-inverse}, $0\notin\sigma(S_{D_n}^{A_{n-1}}(t))$. Thus, by Lemma~\ref{lem:physical-lifts}(ii), $0\notin\sigma(H_{A_n}-t)$.

By \eqref{eq:schurdef} and \eqref{eq:lift-block-inverse},
\[
S^{A_n}(t)=S_{R_n}^{A_{n-1}}(t)
-S_{R_n,D_n}^{A_{n-1}}(t)\bigl(S_{D_n}^{A_{n-1}}(t)\bigr)^{-1}S_{D_n,R_n}^{A_{n-1}}(t).
\]
By \eqref{eq:correction}, for all $x,y\in R_n$,
\begin{equation}\label{eq:decaying-schur-increment}
|S^{A_n}(t;x,y)-S^{A_{n-1}}(t;x,y)|
\le C^\ast(\kappa^{(n-1)})^2\delta_n^{-1}L_n^{-r}k_{L_n}(x,y).
\end{equation}
The bounds $\kappa^{(n-1)}\le2\kappa^{(0)}\lesssim\lambda$ and $k_{L_n}(x,y)\le L_n^{-r}$ now give \eqref{eq:schur-increment} at stage $n$. By \eqref{eq:induction-recursion}, \eqref{eq:induction-hypothesis}, and \eqref{eq:decaying-schur-increment}, for $x,y\in R_n$ with $x\ne y$, we have
\begin{align*}
|S^{A_n}(t;x,y)|
&\le |S^{A_{n-1}}(t;x,y)|+|S^{A_n}(t;x,y)-S^{A_{n-1}}(t;x,y)|\\
&\le\kappa^{(n-1)}\la x-y\ra^{-r}+C^\ast(\kappa^{(n-1)})^2\delta_n^{-1}L_n^{-r}k_{L_n}(x,y)\\
&\le\kappa^{(n-1)}(1+C^\ast\kappa^{(n-1)}\delta_n^{-1}L_n^{-r})\la x-y\ra^{-r}\\
&=\kappa^{(n)}\la x-y\ra^{-r}.
\end{align*}
By \eqref{eq:induction-hypothesis}, \eqref{eq:liftrecursion}, \eqref{eq:submult}, \eqref{eq:row}, and \eqref{eq:row-log}, for $x\in R_n$,
\begin{align*}
&\sum_y|\ell_x^{A_n}(t;y)|w(x-y)\\
&\le M_{n-1}+\sum_{u\in D_n}|\bigl[S^{A_{n-1}}_{R_nD_n}(t)(S^{A_{n-1}}_{D_n}(t))^{-1}\bigr](x,u)|w(x-u)
 \sum_y|\ell_u^{A_{n-1}}(t;y)|w(u-y)\\
&\le
\begin{cases}
M_{n-1}\bigl(1+C^\ast\kappa^{(n-1)}\delta_n^{-1}L_n^{\sigma-r}\bigr),
&\text{under \eqref{eq:superparams}},\\
M_{n-1}\bigl(1+C^\ast\kappa^{(n-1)}\delta_n^{-1}L_n^{-r}(1+\log L_n)^\sigma\bigr),
&\text{under \eqref{eq:critparams}}
\end{cases}=M_n.
\end{align*}

By \eqref{eq:scale-summability} and $\kappa^{(0)}\lesssim\lambda$, for sufficiently small $\lambda>0$,
\[
2C^\ast\kappa^{(0)}\sum_{k\ge1}\delta_k^{-1}L_k^{-r}\le\log2.
\]
Then \eqref{eq:induction-recursion}, \eqref{eq:induction-hypothesis}, and $1+s\le e^s$ for $s\ge0$ give
\[
\kappa^{(n)}
=\kappa^{(0)}\prod_{k=1}^n\bigl(1+C^\ast\kappa^{(k-1)}\delta_k^{-1}L_k^{-r}\bigr)
\le\kappa^{(0)}\exp\!\left(2C^\ast\kappa^{(0)}\sum_{k=1}^n\delta_k^{-1}L_k^{-r}\right)
\le2\kappa^{(0)}\lesssim\lambda.
\]

By \eqref{eq:scale-summability}, $\kappa^{(0)}\lesssim\lambda$, and $M_0\to1$ as $\lambda\downarrow0$, after possibly decreasing $\lambda_0$ independently of $n$, we have, for all $0<\lambda<\lambda_0$,
\[
\begin{cases}
\displaystyle 2C^\ast\kappa^{(0)}\sum_{k\ge1}\delta_k^{-1}L_k^{\sigma-r}\le\log(2/M_0),
&\text{under \eqref{eq:superparams}},\\[2mm]
\displaystyle 2C^\ast\kappa^{(0)}\sum_{k\ge1}\delta_k^{-1}L_k^{-r}(1+\log L_k)^\sigma\le\log(2/M_0),
&\text{under \eqref{eq:critparams}}.
\end{cases}
\]
Then \eqref{eq:induction-recursion}, \eqref{eq:induction-hypothesis}, and $1+s\le e^s$ for $s\ge0$ give
\[
M_n\le
\begin{cases}
\displaystyle M_0\exp\!\left(2C^\ast\kappa^{(0)}\sum_{k=1}^n\delta_k^{-1}L_k^{\sigma-r}\right),
&\text{under \eqref{eq:superparams}},\\[2mm]
\displaystyle M_0\exp\!\left(2C^\ast\kappa^{(0)}\sum_{k=1}^n\delta_k^{-1}L_k^{-r}(1+\log L_k)^\sigma\right),
&\text{under \eqref{eq:critparams}}
\end{cases}
\le M_0 e^{\log(2/M_0)}=2.
\]
This completes the induction and proves (i) and (ii).

\emph{(iii).} Fix $t\in\bbR$ and $x\in\bigcap_{n\ge0}R_n(t)$. Write $A_n=A_n(t)$ and $R_n=R_n(t)$. By \eqref{eq:liftrecursion}, \eqref{eq:submult}, \eqref{eq:uniform}, \eqref{eq:row}, and \eqref{eq:row-log}, we have
\begin{align*}
&\sum_y|\ell_x^{A_n}(t;y)-\ell_x^{A_{n-1}}(t;y)|w(x-y)\\
&\le\sum_{u\in D_n}|\bigl[S^{A_{n-1}}_{R_nD_n}(t)(S^{A_{n-1}}_{D_n}(t))^{-1}\bigr](x,u)|
\sum_y|\ell_u^{A_{n-1}}(t;y)|w(x-y)\\
&\le 2\sum_{u\in D_n}|\bigl[S^{A_{n-1}}_{R_nD_n}(t)(S^{A_{n-1}}_{D_n}(t))^{-1}\bigr](x,u)|w(x-u)\\
&\lesssim\lambda
\begin{cases}
\delta_n^{-1}L_n^{\sigma-r},&\text{under \eqref{eq:superparams}},\\
\delta_n^{-1}L_n^{-r}(1+\log L_n)^\sigma,&\text{under \eqref{eq:critparams}}.
\end{cases}
\end{align*}
Consequently, by \eqref{eq:scale-summability}, for $m>N$ we have
\[
\begin{aligned}
&\sum_y|\ell_x^{A_m}(t;y)-\ell_x^{A_N}(t;y)|w(x-y)\\
&\quad\le\sum_{n=N+1}^m\sum_y
|\ell_x^{A_n}(t;y)-\ell_x^{A_{n-1}}(t;y)|w(x-y)\\
&\quad\lesssim\lambda
\begin{cases}
\displaystyle\sum_{n>N}\delta_n^{-1}L_n^{\sigma-r},&\text{under \eqref{eq:superparams}},\\[2mm]
\displaystyle\sum_{n>N}\delta_n^{-1}L_n^{-r}(1+\log L_n)^\sigma,&\text{under \eqref{eq:critparams}},
\end{cases}
\quad\xrightarrow[N\to\infty]{}0.
\end{aligned}
\]
The space
\[
\left\{f:\bbZ^d\to\mathbb C:
\|f\|_{1,w,x}:=\sum_{y\in\bbZ^d}|f(y)|w(x-y)<\infty\right\}
\]
is complete. Hence there exists a row $\ell_x(t)$ in this space such that
\[
\lim_{n\to\infty}\sum_{y\in\bbZ^d}
|\ell_x^{A_n}(t;y)-\ell_x(t;y)|w(x-y)=0.
\]
\end{proof}

\begin{remark}\label{rem:finite-retention}
For any fixed finite set $F\subseteq\bbZ^d$, replace $x\ne o$ by $x\notin F\cup\{o\}$ in the definition of $A_0$, and $o\notin B$ by $B\cap(F\cup\{o\})=\varnothing$ in \eqref{eq:algorithmtest}. Proposition~\ref{prop:detinduction} remains valid for this construction, with constants independent of $F$.
\end{remark}

\begin{lemma}\label{lem:center}
For $k\ge1$ and every finite component $B\in\mathcal C_k$,
\begin{equation}\label{eq:centergate}
\inf_{s\in I_k}\dist(0,\sigma(S_B^{A_{k-1}}(s)))<\delta_k|B|^p
\quad\Longrightarrow\quad
\sup_{t\in I_k}\dist(0,\sigma(S_B^{A_{k-1}}(t)))\lesssim\delta_k|B|^p.
\end{equation}
\end{lemma}
\begin{proof}
Fix $A=A_{k-1}$ and set
\[
L_B(t)c:=\sum_{x\in B}c_x(\ell_x^A(t))^*,\qquad t\in I_k,\quad c\in\ell^2(B).
\]
By \eqref{eq:schurdef} and \eqref{eq:lift}, we have
\begin{equation}\label{eq:derivative}
\begin{aligned}
-\partial_t S_B^A(t)
&=I_B+H_{BA}(H_A-t)^{-2}H_{AB}\\
&=\begin{pmatrix}I_B&-H_{BA}(H_A-t)^{-1}\end{pmatrix}
\begin{pmatrix}I_B\\-(H_A-t)^{-1}H_{AB}\end{pmatrix}
=L_B(t)^*L_B(t).
\end{aligned}
\end{equation}

By \eqref{eq:submult}, \eqref{eq:uniform}, and Cauchy--Schwarz,
\[
\|(\ell_x^A(t))^*\|_2\le\sum_y|\ell_x^A(t;y)|w(x-y)\le2,
\qquad
\|L_B(t)\|^2\le\sum_{x\in B}\|(\ell_x^A(t))^*\|_2^2\le4|B|.
\]
Integrating \eqref{eq:derivative} gives, for $s,t\in I_k$,
\begin{equation}\label{eq:schur-lipschitz}
\|S_B^A(t)-S_B^A(s)\|\le4|B|\,|t-s|,
\qquad s,t\in I_k.
\end{equation}
Assume that the inequality on the left of \eqref{eq:centergate} holds. Choose $s\in I_k$ such that
\[
\dist(0,\sigma(S_B^A(s)))<\delta_k|B|^p.
\]
Choose a unit eigenvector $v$ of $S_B^A(s)$ with $\|S_B^A(s)v\|_2=\dist(0,\sigma(S_B^A(s)))$. By \eqref{eq:mesh}, $|t-s|\le h_k\le\delta_k/16$. Using \eqref{eq:schur-lipschitz} and $p\ge1$, we obtain
\begin{align*}
\dist(0,\sigma(S_B^A(t)))
&=\min_{\|z\|_2=1}\|S_B^A(t)z\|_2\le\|S_B^A(t)v\|_2\\
&\le\dist(0,\sigma(S_B^A(s)))+\|S_B^A(t)-S_B^A(s)\|\\
&\le\delta_k|B|^p+\tfrac14\delta_k|B|
\lesssim\delta_k|B|^p.
\end{align*}
Taking the supremum over $t\in I_k$ proves \eqref{eq:centergate}.
\end{proof}

\begin{remark}\label{rem:measurability}
For each $x\in\bbZ^d$, the indicator functions $\one_{\{x\in A_n(E)\}}$, $\one_{\{x\in R_n(E)\}}$, and $\one_{\{x\in\Lambda_n(E)\}}$ are jointly measurable in $(\omega,E)$. The matrix elements $S^{A_n(E)}(t;x,y)$, for $x,y\in R_n(E)$ and $t\in I_n(E)$, are jointly measurable in $(\omega,E,t)$.

Indeed, a finite set $B$ is a connected component of $G_{L_n}(R_{n-1}(E))$ precisely when $B\subseteq R_{n-1}(E)$, $B$ is connected in $G_{L_n}(B)$, and no edge joins $B$ to $R_{n-1}(E)\setminus B$. These are countably many measurable conditions. Moreover, continuity in $t$ gives
\[
\inf_{t\in I_n(E)}\dist(0,\sigma(S_B^{A_{n-1}(E)}(t)))
=\inf_{q\in I_n(E)\cap\mathbb Q}\dist(0,\sigma(S_B^{A_{n-1}(E)}(q))).
\]
Thus the selection of the components in $\mathcal P_n(E)$ is measurable. The Neumann series \eqref{eq:initial-neumann} and \eqref{eq:inverse}, together with the Schur complement formula, establish the claims by induction on $n$.
\end{remark}

\section{Tail bounds for component sizes}\label{sec:prob}
Recall that $\mathcal I_k$ is the family of intervals defined in Section~\ref{sec:algorithm}. Fix $N\ge1$ and choose $J_k\in\mathcal I_k$, $0\le k\le N$, such that
\[
I_N\subseteq\cdots\subseteq I_0,\qquad I_k:=\overline{J_k}.
\]
Write $I_N=[a_N,b_N]$ and set $E_*:=(a_N+b_N)/2$.
By Lemma~\ref{lem:center}, for $1\le k\le N$ and finite $B\in\mathcal C_k$,
\[
o\notin B,\ B\notin\mathcal P_k
\quad\Longrightarrow\quad
\dist(0,\sigma(S_B^{A_{k-1}}(E_*)))\lesssim\delta_k|B|^p.
\]
At stage $0$, the definition of $A_0$ gives
\[
x\in R_0\setminus\{o\}\quad\Longrightarrow\quad
|V_x+\lambda T(x,x)-E_*|\le2\delta_0+h_0\lesssim\delta_0.
\]

Fix a finite set $F\subseteq\bbZ^d$. As in Remark~\ref{rem:finite-retention}, set
\[
A_0^F:=\left\{x\notin F\cup\{o\}:
\inf_{t\in I_0}|V_x+\lambda T(x,x)-t|\ge2\delta_0\right\},
\qquad R_0^F:=\bbZ^d\setminus A_0^F.
\]
For $1\le k\le N$, let $\mathcal C_k^F$ be the family of connected components of $G_{L_k}(R_{k-1}^F)$, and define
\[
\mathcal P_k^F:=\left\{B\in\mathcal C_k^F:
\begin{array}{l}
|B|<\infty,\quad B\cap(F\cup\{o\})=\varnothing,\\
\displaystyle\inf_{t\in I_k}\dist(0,\sigma(S_B^{A_{k-1}^F}(t)))\ge\delta_k|B|^p
\end{array}\right\},
\]
\[
D_k^F:=\bigcup_{B\in\mathcal P_k^F}B,\qquad
A_k^F:=A_{k-1}^F\cup D_k^F,\qquad R_k^F:=\bbZ^d\setminus A_k^F.
\]
Set
\[
\mathcal F_{F^c}:=\sigma(V_x:x\notin F),\qquad
\mathcal H_{F,n}:=\{\omega\in\Omega:F\subseteq R_n(\omega)\},\qquad 0\le n\le N.
\]
For each fixed $B\subseteq F$ and $1\le k\le N$, define
\begin{equation}\label{eq:replay}
K_{B,k}:=S_B^{A_{k-1}^F}(E_*)-\diag(V_x:x\in B).
\end{equation}
At stage $0$, set
\[
\mathcal C_0:=\{\{x\}:x\in\bbZ^d\},\qquad
\mathcal P_0:=\{\{x\}:x\in A_0\}.
\]

\begin{lemma}\label{lem:replay}
The following hold.
\begin{enumerate}
\item[(i)] For $0\le k\le N$, the sets $A_k^F$ and $R_k^F$ are $\mathcal F_{F^c}$-measurable. For every fixed $B\subseteq F$ and $1\le k\le N$, $K_{B,k}$ is an $\mathcal F_{F^c}$-measurable self-adjoint matrix on $\ell^2(B)$.
\item[(ii)] For $0\le n\le N$ and $\omega\in\mathcal H_{F,n}$,
\[
A_k^F(\omega)=A_k(\omega),\qquad R_k^F(\omega)=R_k(\omega),
\qquad 0\le k\le n.
\]
\item[(iii)] Let $0\le k\le j\le N$ and suppose that
\[
F=\bigcup_{B\in\mathcal G}B,\qquad
\mathcal G\subseteq\mathcal C_j\setminus\mathcal P_j.
\]
Then, for every $B'\in\mathcal C_k\setminus\mathcal P_k$,
\[
B'\cap F\ne\varnothing\quad\Longrightarrow\quad B'\subseteq F.
\]
\end{enumerate}
\end{lemma}
\begin{proof}
(i) For $k=0$,
\[
A_0^F=\{x\notin F\cup\{o\}:\inf_{t\in I_0}|V_x+\lambda T(x,x)-t|\ge2\delta_0\}.
\]
This set is $\mathcal F_{F^c}$-measurable, since its definition involves only the random variables outside $F$. Assume inductively that $A_{k-1}^F$ is $\mathcal F_{F^c}$-measurable. Since $A_{k-1}^F\cap F=\varnothing$, for every finite $B'\in\mathcal C_k^F$ with $B'\cap(F\cup\{o\})=\varnothing$,
\[
S_{B'}^{A_{k-1}^F}(t)
=H_{B'B'}-tI_{B'}-H_{B'A_{k-1}^F}(H_{A_{k-1}^F}-t)^{-1}H_{A_{k-1}^FB'}.
\]
The measurability argument in Remark~\ref{rem:measurability} applies to the modified construction, so $\mathcal P_k^F$ and $D_k^F$ are $\mathcal F_{F^c}$-measurable. Consequently,
\[
A_k^F=A_{k-1}^F\cup D_k^F,\qquad
R_k^F=\bbZ^d\setminus A_k^F
\]
are also $\mathcal F_{F^c}$-measurable. For $B\subseteq F$, \eqref{eq:replay} gives
\[
K_{B,k}=\lambda T_{BB}-E_*I_B
-H_{BA_{k-1}^F}(H_{A_{k-1}^F}-E_*)^{-1}H_{A_{k-1}^FB},
\]
which is self-adjoint and $\mathcal F_{F^c}$-measurable.

\medskip
(ii) Fix $0\le n\le N$ and $\omega\in\mathcal H_{F,n}$. Then
\[
F\subseteq R_n(\omega)\subseteq R_k(\omega),\qquad 0\le k\le n.
\]
For $k=0$, we have $A_0\cap F=\varnothing$, so $A_0^F=A_0$ and $R_0^F=R_0$. For $1\le k\le n$, assume that $(A_{k-1}^F,R_{k-1}^F)=(A_{k-1},R_{k-1})$. Since $F\subseteq R_n\subseteq R_k$, every component in $\mathcal P_k$ is disjoint from $F$. Hence the definitions give
\[
\mathcal P_k^F=\mathcal P_k
\quad\Longrightarrow\quad D_k^F=D_k
\quad\Longrightarrow\quad (A_k^F,R_k^F)=(A_k,R_k).
\]
This proves (ii) by induction.

\medskip
(iii) Let $B'\in\mathcal C_k\setminus\mathcal P_k$ satisfy $B'\cap F\ne\varnothing$. If $k<j$, choose $x\in B'\cap F$, and let $B_i$ be the unique member of $\mathcal C_i$ containing $x$, for $k+1\le i\le j$. Since $F\subseteq R_j$, $x\in R_i$ for $0\le i\le j$. Thus $B_i\notin\mathcal P_i$ for $k+1\le i\le j$. Since $L_{i+1}\ge L_i$,
\[
B'\subseteq B_{k+1}\subseteq\cdots\subseteq B_j,
\qquad B_i\in\mathcal C_i\setminus\mathcal P_i,
\quad k+1\le i\le j.
\]
Since $x\in B_j\cap F$, we have $B_j\in\mathcal G$, and hence
\[
B'\subseteq B_j\subseteq F.
\]
For $k=j$,
\[
B'\cap F\ne\varnothing\ \Longrightarrow\
\exists B\in\mathcal G:\ B'\cap B\ne\varnothing
\ \Longrightarrow\ B'=B\subseteq F.
\]
\end{proof}

For a fixed nonempty finite $F$, define
\[
\begin{aligned}
\pi_0(F)&:=\{\{x\}:x\in F\},\\
G_k(F)&:=\left(F,\{\{x,y\}:x,y\in F,\ 0<|x-y|\le L_k\}\right),\\
\pi_k(F)&:=\{B:B\text{ is a connected component of }G_k(F)\},\qquad 1\le k\le N.
\end{aligned}
\]
Then
\[
\forall B\in\pi_{k-1}(F)\ \exists B'\in\pi_k(F):\ B\subseteq B',
\qquad b_k(F):=|\pi_{k-1}(F)|-|\pi_k(F)|\ge0.
\]
Suppose $\pi_N(F)=\{F\}$, and set
\[
\begin{aligned}
\mathcal V(F)&:=\bigcup_{k=0}^N\pi_k(F),\\
\operatorname{par}(B)&:=\min_{\subseteq}\{B'\in\mathcal V(F):B\subsetneq B'\},
\qquad B\in\mathcal V(F)\setminus\{F\},\\
\ell(B)&:=\max\{0\le k\le N:B\in\pi_k(F)\},
\qquad B\in\mathcal V(F),\\
\mathcal M_F&:=\bigl(\mathcal V(F),\{\{B,\operatorname{par}(B)\}:B\in\mathcal V(F)\setminus\{F\}\}\bigr).
\end{aligned}
\]
Define
\[
\begin{aligned}
\mathcal V_{\rm int}&:=\{v\in\mathcal V(F):|v|\ge2\},\\
\operatorname{ch}(v)&:=\{u\in\mathcal V(F)\setminus\{F\}:\operatorname{par}(u)=v\},\qquad v\in\mathcal V_{\rm int},\\
\Gamma&:=\prod_{v\in\mathcal V_{\rm int}}\operatorname{ch}(v),\qquad \gamma=(c_\gamma(v))_{v\in\mathcal V_{\rm int}}\in\Gamma,\\
h_\gamma(v)&:=\begin{cases}x,&v=\{x\},\\h_\gamma(c_\gamma(v)),&v\in\mathcal V_{\rm int},\end{cases}\qquad\gamma\in\Gamma,\\
\mathcal T_\gamma&:=\{F\}\cup\bigcup_{v\in\mathcal V_{\rm int}}
\bigl(\operatorname{ch}(v)\setminus\{c_\gamma(v)\}\bigr).
\end{aligned}
\]
For $v\in\mathcal V(F)$, also set
\[
\begin{aligned}
\mathcal V(v)&:=\{u\in\mathcal V(F):u\subseteq v\},\qquad
\mathcal V_{\rm int}(v):=\mathcal V(v)\cap\mathcal V_{\rm int},\\
\Gamma_v&:=\prod_{u\in\mathcal V_{\rm int}(v)}\operatorname{ch}(u),\\
\mathcal T_{\gamma,v}&:=\{v\}\cup\bigcup_{u\in\mathcal V_{\rm int}(v)}
\bigl(\operatorname{ch}(u)\setminus\{c_\gamma(u)\}\bigr).
\end{aligned}
\]

\begin{lemma}\label{lem:heads}
Let $m=|F|$ and, for each $v\in\mathcal V(F)$, let
\[
p_v:v\to[0,1],\qquad\sum_{x\in v}p_v(x)=1.
\]
Then the following hold.
\begin{enumerate}
\item[(i)] One has
\begin{equation}\label{eq:headidentity}
\sum_{\gamma\in\Gamma}\prod_{v\in\mathcal T_\gamma}p_v(h_\gamma(v))=1.
\end{equation}
\item[(ii)] For every $\gamma\in\Gamma$, the map $h_\gamma:\mathcal T_\gamma\to F$ is a bijection. In particular, $|\mathcal T_\gamma|=m$.
\item[(iii)] One has $|\Gamma|\le2^{m-1}$.
\end{enumerate}
\end{lemma}
\begin{proof}
(i) For $x\in v$, set
\begin{equation}\label{eq:subtree-normalization}
Z_v(x):=\sum_{\substack{\gamma\in\Gamma_v\\h_\gamma(v)=x}}
\prod_{u\in\mathcal T_{\gamma,v}\setminus\{v\}}p_u(h_\gamma(u)).
\end{equation}
We prove $Z_v(x)=1$ by induction on $|v|$. If $v=\{x\}$, the product in the definition is empty, so $Z_v(x)=1$. Now let $|v|\ge2$ and assume inductively that $Z_u(y)=1$ for every $u\in\operatorname{ch}(v)$ and $y\in u$. Fix $x\in v$, and let $c$ be the unique member of $\operatorname{ch}(v)$ containing $x$. Then
\begin{equation}\label{eq:chosen-child}
h_\gamma(v)=x\iff c_\gamma(v)=c,\quad h_\gamma(c)=x.
\end{equation}
For such $\gamma$, we have
\begin{equation}\label{eq:child-subtree-split}
\mathcal T_{\gamma,v}\setminus\{v\}
=\bigl(\mathcal T_{\gamma,c}\setminus\{c\}\bigr)
\sqcup\bigsqcup_{u\in\operatorname{ch}(v)\setminus\{c\}}\mathcal T_{\gamma,u}.
\end{equation}
By \eqref{eq:subtree-normalization}, \eqref{eq:chosen-child}, and \eqref{eq:child-subtree-split}, we have
\[
\begin{aligned}
Z_v(x)
&=\sum_{\substack{\gamma\in\Gamma_v\\c_\gamma(v)=c,\ h_\gamma(c)=x}}
\left(\prod_{u\in\mathcal T_{\gamma,c}\setminus\{c\}}p_u(h_\gamma(u))\right)
\prod_{u\in\operatorname{ch}(v)\setminus\{c\}}
\left(\prod_{a\in\mathcal T_{\gamma,u}}p_a(h_\gamma(a))\right)\\
&=Z_c(x)\prod_{u\in\operatorname{ch}(v)\setminus\{c\}}
\left(\sum_{\gamma\in\Gamma_u}p_u(h_\gamma(u))
\prod_{a\in\mathcal T_{\gamma,u}\setminus\{u\}}p_a(h_\gamma(a))\right)\\
&=Z_c(x)\prod_{u\in\operatorname{ch}(v)\setminus\{c\}}
\left(\sum_{y\in u}p_u(y)
\sum_{\substack{\gamma\in\Gamma_u\\h_\gamma(u)=y}}
\prod_{a\in\mathcal T_{\gamma,u}\setminus\{u\}}p_a(h_\gamma(a))\right)\\
&=Z_c(x)\prod_{u\in\operatorname{ch}(v)\setminus\{c\}}
\left(\sum_{y\in u}p_u(y)Z_u(y)\right)\\
&=\prod_{u\in\operatorname{ch}(v)\setminus\{c\}}
\left(\sum_{y\in u}p_u(y)\right)=1.
\end{aligned}
\]
Consequently,
\[
\begin{aligned}
\sum_{\gamma\in\Gamma}\prod_{v\in\mathcal T_\gamma}p_v(h_\gamma(v))
&=\sum_{x\in F}p_F(x)
\sum_{\substack{\gamma\in\Gamma\\h_\gamma(F)=x}}
\prod_{v\in\mathcal T_\gamma\setminus\{F\}}p_v(h_\gamma(v))\\
&=\sum_{x\in F}p_F(x)Z_F(x)=\sum_{x\in F}p_F(x)=1.
\end{aligned}
\]

\medskip
(ii) We prove by induction on $|v|$ that
\begin{equation}\label{eq:subtree-heads}
v=\bigsqcup_{u\in\mathcal T_{\gamma,v}}\{h_\gamma(u)\}.
\end{equation}
For $|v|=1$, this is immediate. Assume inductively that
\[
a=\bigsqcup_{u\in\mathcal T_{\gamma,a}}\{h_\gamma(u)\},
\qquad a\in\operatorname{ch}(v).
\]
For $v\in\mathcal V_{\rm int}$, by definition,
\[
\mathcal T_{\gamma,v}=\{v\}\sqcup
\bigl(\mathcal T_{\gamma,c_\gamma(v)}\setminus\{c_\gamma(v)\}\bigr)
\sqcup\bigsqcup_{a\in\operatorname{ch}(v)\setminus\{c_\gamma(v)\}}\mathcal T_{\gamma,a}.
\]
Thus,
\[
\begin{aligned}
\bigsqcup_{u\in\mathcal T_{\gamma,v}}\{h_\gamma(u)\}
&=\{h_\gamma(v)\}
\sqcup\bigsqcup_{u\in\mathcal T_{\gamma,c_\gamma(v)}\setminus\{c_\gamma(v)\}}\{h_\gamma(u)\}
\sqcup\bigsqcup_{a\in\operatorname{ch}(v)\setminus\{c_\gamma(v)\}}
\bigsqcup_{u\in\mathcal T_{\gamma,a}}\{h_\gamma(u)\}\\
&=\{h_\gamma(c_\gamma(v))\}
\sqcup\bigl(c_\gamma(v)\setminus\{h_\gamma(c_\gamma(v))\}\bigr)
\sqcup\bigsqcup_{a\in\operatorname{ch}(v)\setminus\{c_\gamma(v)\}}a\\
&=c_\gamma(v)\sqcup\bigsqcup_{a\in\operatorname{ch}(v)\setminus\{c_\gamma(v)\}}a=v.
\end{aligned}
\]
Taking $v=F$ in \eqref{eq:subtree-heads} shows that $h_\gamma:\mathcal T_\gamma\to F$ is a bijection. Hence $|\mathcal T_\gamma|=m$.

\medskip
(iii) For every $v\in\mathcal V_{\rm int}$, $|\operatorname{ch}(v)|\ge2$. Moreover,
\[
\sum_{v\in\mathcal V_{\rm int}}|\operatorname{ch}(v)|
=|\mathcal V(F)|-1,\qquad |\mathcal V(F)|=|\mathcal V_{\rm int}|+m.
\]
Consequently,
\[
\sum_{v\in\mathcal V_{\rm int}}\bigl(|\operatorname{ch}(v)|-1\bigr)=m-1.
\]
Using $q\le2^{q-1}$ for integers $q\ge2$, we obtain
\[
|\Gamma|=\prod_{v\in\mathcal V_{\rm int}}|\operatorname{ch}(v)|
\le2^{\sum_{v\in\mathcal V_{\rm int}}(|\operatorname{ch}(v)|-1)}
=2^{m-1}.
\]
\end{proof}

For $v\in\mathcal V(F)$ with $\ell(v)\ge1$, \eqref{eq:replay} gives
\[
K_{v,\ell(v)}=S_v^{A_{\ell(v)-1}^F}(E_*)-\diag(V_x:x\in v).
\]
Now, for each $v\in\mathcal V(F)$, set
\begin{equation}\label{eq:vertex-spectral-data}
\begin{aligned}
M_v&:=\begin{cases}
\diag(V_x:x\in v)+K_{v,\ell(v)},&\ell(v)\ge1,\\
V_x+\lambda T(x,x)-E_*,&\ell(v)=0,\ v=\{x\},
\end{cases}\\
J_v&:=[-3\delta_{\ell(v)}|v|^p,3\delta_{\ell(v)}|v|^p],\\
\Phi_v(x)&:=\langle e_x,\one_{J_v}(M_v)e_x\rangle,\qquad x\in v.
\end{aligned}
\end{equation}
Recall from \eqref{eq:gatecost} that
\[
(g_n,P)=\begin{cases}
(\delta_n^\rho,p\rho),&\text{under \eqref{eq:superparams}},\\
(\delta_n^\rho j_n^{-\beta},p\rho+1),&\text{under \eqref{eq:critparams}}.
\end{cases}
\]

\begin{lemma}\label{lem:integration}
Let $\mathcal H$ be a measurable event. The following hold.
\begin{enumerate}
\item[(i)] If
\[
\mathcal H\subseteq\bigcap_{v\in\mathcal V(F)}
\{\sigma(M_v)\cap J_v\ne\varnothing\},
\]
then
\begin{equation}\label{eq:historysum}
\Prob(\mathcal H)\le
\sum_{\gamma\in\Gamma}\prod_{v\in\mathcal T_\gamma}Cg_{\ell(v)}|v|^P.
\end{equation}
\item[(ii)] Fix $h_0\in F$. If
\[
\mathcal H\subseteq\bigcap_{v\in\mathcal V(F)\setminus\{F\}}
\{\sigma(M_v)\cap J_v\ne\varnothing\},
\]
then
\begin{equation}\label{eq:omit-root-bound}
\Prob(\mathcal H)\le
\sum_{\substack{\gamma\in\Gamma\\h_\gamma(F)=h_0}}
\prod_{v\in\mathcal T_\gamma\setminus\{F\}}Cg_{\ell(v)}|v|^P.
\end{equation}
\item[(iii)] Suppose $o\in F$. If
\[
\mathcal H\subseteq\bigcap_{\substack{v\in\mathcal V(F)\\o\notin v}}
\{\sigma(M_v)\cap J_v\ne\varnothing\},
\]
then
\begin{equation}\label{eq:protected-root-bound}
\Prob(\mathcal H)\le
\sum_{\substack{\gamma\in\Gamma\\h_\gamma(F)=o}}
\prod_{v\in\mathcal T_\gamma\setminus\{F\}}Cg_{\ell(v)}|v|^P.
\end{equation}
\end{enumerate}
\end{lemma}
\begin{proof}
(i) On $\mathcal H$, for each $v\in\mathcal V(F)$ choose
\[
M_v\psi_v=\xi_v\psi_v,\qquad \xi_v\in J_v,\qquad \|\psi_v\|_2=1,
\]
and set
\[
p_v(x):=|\psi_v(x)|^2,\qquad
\sum_{x\in v}p_v(x)=\|\psi_v\|_2^2=1.
\]
Since $\one_{J_v}(M_v)\psi_v=\psi_v$,
\begin{equation}\label{eq:pv-phi}
p_v(x)=\bigl|\langle\one_{J_v}(M_v)e_x,\psi_v\rangle\bigr|^2
\le\|\one_{J_v}(M_v)e_x\|_2^2=\Phi_v(x).
\end{equation}
By Lemma~\ref{lem:heads}(i) and \eqref{eq:pv-phi}, on $\mathcal H$ we have
\[
1=\sum_{\gamma\in\Gamma}\prod_{v\in\mathcal T_\gamma}p_v(h_\gamma(v))
\le\sum_{\gamma\in\Gamma}\prod_{v\in\mathcal T_\gamma}\Phi_v(h_\gamma(v)).
\]
Hence, for every $\omega$,
\begin{equation}\label{eq:history-pointwise}
\one_{\mathcal H}\le\sum_{\gamma\in\Gamma}
\prod_{v\in\mathcal T_\gamma}\Phi_v(h_\gamma(v)).
\end{equation}
Fix $(V_x)_{x\notin F}$ and $\gamma\in\Gamma$. Choose an ordering satisfying
\begin{equation}\label{eq:block-order}
\mathcal T_\gamma=\{v_1,\ldots,v_m\},\qquad v_1=F,\qquad
v_j\subsetneq v_i\ \Longrightarrow\ i<j.
\end{equation}
Set $h_i:=h_\gamma(v_i)$ for $1\le i\le m$. By Lemma~\ref{lem:heads}(ii), $\{h_1,\ldots,h_m\}=F$.
For $i<j$, either $v_i\cap v_j=\varnothing$ or $v_j\subsetneq v_i$. In the latter case, $v_j\in\mathcal T_{\gamma,v_i}\setminus\{v_i\}$, and, by \eqref{eq:subtree-heads},
\[
v_j=\bigsqcup_{u\in\mathcal T_{\gamma,v_j}}\{h_\gamma(u)\}
\subseteq\bigsqcup_{u\in\mathcal T_{\gamma,v_i}\setminus\{v_i\}}\{h_\gamma(u)\}
=v_i\setminus\{h_i\}.
\]
By \eqref{eq:vertex-spectral-data} and Lemma~\ref{lem:replay}(i), $\Phi_{v_j}(h_j)$ depends only on $(V_x)_{x\in v_j}$. Hence it is independent of $V_{h_i}$ for $i<j$.

Let $B$ be a finite set with $|B|=m$, $x\in B$, and $M$ a self-adjoint matrix on $\ell^2(B)$. Under \eqref{eq:superparams}, apply Corollary~\ref{cor:gate}(i) with $p=2r+1$, $\delta=\delta_n$, and $C_0=3$. Under \eqref{eq:critparams}, take $n_0$ sufficiently large and apply Corollary~\ref{cor:gate}(ii) with the same parameters. In this case,
\[
\log(1/\delta_n)=rj_n\log4-a\log j_n\asymp j_n.
\]
Thus, by \eqref{eq:gatecost}, in both cases we obtain
\begin{equation}\label{eq:scalegate}
\int_{\bbR}\langle e_x,
\one_{[-3\delta_nm^p,3\delta_nm^p]}(M+t|e_x\rangle\langle e_x|)e_x\rangle\,d\mu(t)
\lesssim g_nm^P.
\end{equation}

If $\ell(v_i)=0$, then $v_i=\{h_i\}$ and
\[
\int_{\bbR}\Phi_{v_i}(h_i)\,d\mu(V_{h_i})
=\int_{\bbR}\one_{[-3\delta_0,3\delta_0]}
\bigl(t+\lambda T(h_i,h_i)-E_*\bigr)\,d\mu(t)
\le S_\mu(6\delta_0)\le Cg_0.
\]
For $\ell(v_i)\ge1$, apply \eqref{eq:scalegate} with $n=\ell(v_i)$ and $m=|v_i|$. In either case,
\[
\int_{\bbR}\Phi_{v_i}(h_i)\,d\mu(V_{h_i})\le Cg_{\ell(v_i)}|v_i|^P.
\]
Write $d\mu^{\otimes F}:=\prod_{x\in F}d\mu(V_x)$. Tonelli's theorem gives
\begin{align}
\int_{\bbR^F}\prod_{i=1}^m\Phi_{v_i}(h_i)\,d\mu^{\otimes F}
&=\int_{\bbR^{F\setminus\{h_1\}}}
\left(\int_{\bbR}\Phi_{v_1}(h_1)\,d\mu(V_{h_1})\right)
\prod_{i=2}^m\Phi_{v_i}(h_i)\,d\mu^{\otimes(F\setminus\{h_1\})}\notag\\
&\le Cg_{\ell(v_1)}|v_1|^P\int_{\bbR^{F\setminus\{h_1\}}}\prod_{i=2}^m\Phi_{v_i}(h_i)\,
 d\mu^{\otimes(F\setminus\{h_1\})}\notag\\
&\le\cdots\le C^m\prod_{i=1}^mg_{\ell(v_i)}|v_i|^P.\label{eq:explicit-integration}
\end{align}
Integrating \eqref{eq:history-pointwise} with respect to $\Prob$ and using \eqref{eq:explicit-integration}, we obtain
\[
\Prob(\mathcal H)=\int\one_{\mathcal H}\,d\Prob
\le\sum_{\gamma\in\Gamma}\int\prod_{i=1}^m\Phi_{v_i}(h_i)\,d\Prob
\le\sum_{\gamma\in\Gamma}C^m\prod_{i=1}^mg_{\ell(v_i)}|v_i|^P.
\]

\medskip
(ii) Fix $h_0\in F$ and set
\[
p_F(x):=\one_{\{h_0\}}(x).
\]
On $\mathcal H$, for each $v\ne F$, choose a unit eigenvector $\psi_v$ of $M_v$ with eigenvalue in $J_v$, and set $p_v(x):=|\psi_v(x)|^2$. By Lemma~\ref{lem:heads}(i) and \eqref{eq:pv-phi}, on $\mathcal H$,
\[
\begin{aligned}
1&=\sum_{\gamma\in\Gamma}p_F(h_\gamma(F))
\prod_{v\in{\mathcal T_\gamma\setminus\{F\}}}p_v(h_\gamma(v))\\
&=\sum_{\substack{\gamma\in\Gamma\\h_\gamma(F)=h_0}}
\prod_{v\in{\mathcal T_\gamma\setminus\{F\}}}p_v(h_\gamma(v))
\le\sum_{\substack{\gamma\in\Gamma\\h_\gamma(F)=h_0}}
\prod_{v\in{\mathcal T_\gamma\setminus\{F\}}}\Phi_v(h_\gamma(v)).
\end{aligned}
\]
Hence, for every $\omega$,
\begin{equation}\label{eq:omit-root-indicator}
\one_{\mathcal H}\le
\sum_{\substack{\gamma\in\Gamma\\h_\gamma(F)=h_0}}
\prod_{v\in\mathcal T_\gamma\setminus\{F\}}\Phi_v(h_\gamma(v)).
\end{equation}
For every $\gamma\in\Gamma$ with $h_\gamma(F)=h_0$,
\[
|{\mathcal T_\gamma\setminus\{F\}}|=m-1,\qquad
\{h_\gamma(v):v\in{\mathcal T_\gamma\setminus\{F\}}\}=F\setminus\{h_0\}.
\]
Order $\mathcal T_\gamma\setminus\{F\}=\{v_1,\ldots,v_{m-1}\}$ so that the implication in \eqref{eq:block-order} holds, and set $h_i:=h_\gamma(v_i)$. Fix $(V_x)_{x\notin F}$ and $V_{h_0}$. For $m\ge2$, as in \eqref{eq:explicit-integration},
\[
\int_{\bbR^{F\setminus\{h_0\}}}
\prod_{v\in{\mathcal T_\gamma\setminus\{F\}}}\Phi_v(h_\gamma(v))\,
 d\mu^{\otimes(F\setminus\{h_0\})}
\le C^{m-1}\prod_{v\in{\mathcal T_\gamma\setminus\{F\}}}g_{\ell(v)}|v|^P.
\]
The case $m=1$ is immediate. It follows that
\[
\Prob(\mathcal H)=\int\one_{\mathcal H}\,d\Prob
\le\sum_{\substack{\gamma\in\Gamma\\h_\gamma(F)=h_0}}
\int\prod_{v\in{\mathcal T_\gamma\setminus\{F\}}}\Phi_v(h_\gamma(v))\,d\Prob
\le\sum_{\substack{\gamma\in\Gamma\\h_\gamma(F)=h_0}}
C^{m-1}\prod_{v\in{\mathcal T_\gamma\setminus\{F\}}}g_{\ell(v)}|v|^P.
\]

\medskip
(iii) Set
\[
h_0:=o,\qquad p_v(x):=\one_{\{o\}}(x),\qquad o\in v,\quad x\in v,
\]
and choose $p_v$ as above for $o\notin v$. For $h_\gamma(F)=o$ and $v\in{\mathcal T_\gamma\setminus\{F\}}$, \eqref{eq:subtree-heads} gives
\[
v=\bigsqcup_{u\in\mathcal T_{\gamma,v}}\{h_\gamma(u)\}
\subseteq\{h_\gamma(u):u\in{\mathcal T_\gamma\setminus\{F\}}\}=F\setminus\{o\}.
\]
On $\mathcal H$, Lemma~\ref{lem:heads}(i) therefore yields
\[
\begin{aligned}
1&=\sum_{\gamma\in\Gamma}p_F(h_\gamma(F))\prod_{v\in{\mathcal T_\gamma\setminus\{F\}}}p_v(h_\gamma(v))\\
&=\sum_{\substack{\gamma\in\Gamma\\h_\gamma(F)=o}}\prod_{v\in{\mathcal T_\gamma\setminus\{F\}}}p_v(h_\gamma(v))
\le\sum_{\substack{\gamma\in\Gamma\\h_\gamma(F)=o}}\prod_{v\in{\mathcal T_\gamma\setminus\{F\}}}\Phi_v(h_\gamma(v)).
\end{aligned}
\]
Hence, for every $\omega$,
\[
\one_{\mathcal H}\le
\sum_{\substack{\gamma\in\Gamma\\h_\gamma(F)=o}}
\prod_{v\in\mathcal T_\gamma\setminus\{F\}}\Phi_v(h_\gamma(v)).
\]
The integration argument in (ii), with $h_0=o$, gives \eqref{eq:protected-root-bound}.
\end{proof}

For each finite nonempty $F\subseteq\bbZ^d$, define
\[
\mathfrak E(F):=\left\{
\mathcal E\subseteq\{\{x,y\}:x,y\in F,\ x\ne y\}:
(F,\mathcal E)\text{ is a tree}
\right\}.
\]
Here a tree is a connected graph with no cycles.
For $x_0\in F$, $\{\{x_0,x\}:x\in F\setminus\{x_0\}\}\in\mathfrak E(F)$, so $\mathfrak E(F)\ne\varnothing$. Fix
\[
\mathcal E_F\in\underset{\mathcal E\in\mathfrak E(F)}{\operatorname{arg\,min}}
\sum_{\{x,y\}\in\mathcal E}|x-y|.
\]

\begin{lemma}\label{lem:history-trees}
Choose $C_*$ in \eqref{eq:treekernel} sufficiently large and fix it. Then the following hold.
\begin{enumerate}
\item[(i)] Let $F\subseteq\bbZ^d$ be finite, with
\[
m:=|F|\ge2,\qquad \pi_N(F)=\{F\}.
\]
Then
\begin{equation}\label{eq:history-edge-bound}
\sum_{\gamma\in\Gamma}\prod_{v\in\mathcal T_\gamma\setminus\{F\}}Cg_{\ell(v)}|v|^P
\lesssim \prod_{\{x,y\}\in \mathcal E_F}K(|x-y|).
\end{equation}
\item[(ii)] One has
\begin{equation}\label{eq:Q}
\begin{aligned}
Q&\lesssim \sum_{k\ge1}L_{k-1}^{\alpha d-a'\rho}
\xrightarrow[L_0\to\infty]{}0,&&\text{under \eqref{eq:superparams}},\\
Q&\lesssim \sum_{j\ge n_0}j^{2d+(a+1)\rho+3/2-\beta}
\xrightarrow[n_0\to\infty]{}0,&&\text{under \eqref{eq:critparams}}.
\end{aligned}
\end{equation}
\item[(iii)] For every $x\in\bbZ^d$ and integer $m\ge2$,
\begin{equation}\label{eq:treesum}
\sum_{\substack{F\subseteq\bbZ^d\\x\in F,\ |F|=m}}
\ \sum_{\mathcal E\in\mathfrak E(F)}\prod_{\{u,v\}\in\mathcal E}K(|u-v|)
\le\frac{m^{m-2}}{(m-1)!}(Q/\mathrm e)^{m-1}\le Q^{m-1}.
\end{equation}
\end{enumerate}
\end{lemma}
\begin{proof}
(i) By the definition of $b_k(F)$,
\begin{equation}\label{eq:merger-total}
\sum_{k=1}^N b_k(F)=|\pi_0(F)|-|\pi_N(F)|=m-1.
\end{equation}
For $1\le k\le N$, each block in $\pi_k(F)$ that merges $q\ge2$ blocks of $\pi_{k-1}(F)$ contributes $q-1$ blocks $v$ to $\mathcal T_\gamma$ with $\ell(v)=k-1$. A block that persists from $\pi_{k-1}(F)$ contributes zero. Hence
\begin{equation}\label{eq:merger-counts}
\begin{aligned}
\#\{v\in\mathcal T_\gamma\setminus\{F\}:\ell(v)=k-1\}
&=\sum_{B\in\pi_k(F)}
\bigl(\#\{v\in\pi_{k-1}(F):v\subseteq B\}-1\bigr)\\
&=|\pi_{k-1}(F)|-|\pi_k(F)|=b_k(F).
\end{aligned}
\end{equation}
\smallskip\noindent\textit{Case 1: Assume \eqref{eq:superparams}.} For $s\ge1$, $\log t\le t/\mathrm e$ with $t=sL_k^{-\eta/P}$ gives
\begin{equation}\label{eq:absorbpoly}
P\log s-\eta\log L_k\le \frac{P}{\mathrm e}sL_k^{-\eta/P}.
\end{equation}
Since $\{v\in{\mathcal T_\gamma\setminus\{F\}}:\ell(v)=k\}\subseteq\pi_k(F)$,
\begin{equation}\label{eq:layer-size-bound}
\sum_{\substack{v\in\mathcal T_\gamma\setminus\{F\}\\\ell(v)=k}}|v|
=\left|\bigsqcup_{\substack{v\in\mathcal T_\gamma\setminus\{F\}\\\ell(v)=k}}v\right|\le m.
\end{equation}
By \eqref{eq:superparams},
\begin{equation}\label{eq:poly-scale-summability}
\sum_{k\ge0}L_k^{-\eta/P}<\infty.
\end{equation}
By \eqref{eq:absorbpoly}, \eqref{eq:layer-size-bound}, and \eqref{eq:poly-scale-summability},
\begin{equation}\label{eq:absorb-size-poly}
\begin{aligned}
\prod_{v\in{\mathcal T_\gamma\setminus\{F\}}}|v|^P L_{\ell(v)}^{-\eta}
&=\exp\!\left(\sum_{v\in{\mathcal T_\gamma\setminus\{F\}}}[P\log|v|-\eta\log L_{\ell(v)}]\right)\\
&\le\exp\!\left(\frac{P}{\mathrm e}\sum_{v\in{\mathcal T_\gamma\setminus\{F\}}}|v|L_{\ell(v)}^{-\eta/P}\right)\\
&=\exp\!\left(\frac{P}{\mathrm e}\sum_{k=0}^{N-1}L_k^{-\eta/P}
\sum_{\substack{v\in{\mathcal T_\gamma\setminus\{F\}}\\\ell(v)=k}}|v|\right)\\
&\le\exp\!\left(\frac{P}{\mathrm e} m\sum_{k\ge0}L_k^{-\eta/P}\right)\le C^m.
\end{aligned}
\end{equation}
By \eqref{eq:superparams} and \eqref{eq:gatecost}, $g_{\ell(v)}=L_{\ell(v)}^{-a\rho}$. Using \eqref{eq:absorb-size-poly}, \eqref{eq:merger-counts}, and $\eta=\rho(a-a')$, we obtain, for every $\gamma\in\Gamma$,
\begin{equation}\label{eq:virtualsizepoly}
\begin{aligned}
\prod_{v\in{\mathcal T_\gamma\setminus\{F\}}}g_{\ell(v)}|v|^P
&=\left(\prod_{v\in{\mathcal T_\gamma\setminus\{F\}}}|v|^P L_{\ell(v)}^{-\eta}\right)
\prod_{v\in{\mathcal T_\gamma\setminus\{F\}}}L_{\ell(v)}^{-a'\rho}\\
&\le C^m\prod_{k=1}^N L_{k-1}^{-a'\rho\#\{v\in{\mathcal T_\gamma\setminus\{F\}}:\ell(v)=k-1\}}\\
&=C^m\prod_{k=1}^N L_{k-1}^{-a'\rho b_k(F)}.
\end{aligned}
\end{equation}
\smallskip\noindent\textit{Case 2: Assume \eqref{eq:critparams}.} Then
\begin{equation}\label{eq:absorblog}
P\log s-\eta\log j_k\le \frac{P}{\mathrm e}sj_k^{-\eta/P},\qquad s\ge1.
\end{equation}
Since $j_k=k+n_0$ and $\eta/P=1+(2P)^{-1}>1$,
\begin{equation}\label{eq:log-scale-summability}
\sum_{k\ge0}j_k^{-\eta/P}<\infty.
\end{equation}
By \eqref{eq:absorblog}, \eqref{eq:layer-size-bound}, and \eqref{eq:log-scale-summability},
\begin{equation}\label{eq:absorb-size-log}
\begin{aligned}
\prod_{v\in{\mathcal T_\gamma\setminus\{F\}}}|v|^Pj_{\ell(v)}^{-\eta}
&=\exp\!\left(\sum_{v\in{\mathcal T_\gamma\setminus\{F\}}}[P\log|v|-\eta\log j_{\ell(v)}]\right)\\
&\le\exp\!\left(\frac{P}{\mathrm e}\sum_{k=0}^{N-1}j_k^{-\eta/P}
\sum_{\substack{v\in{\mathcal T_\gamma\setminus\{F\}}\\\ell(v)=k}}|v|\right)\\
&\le\exp\!\left(\frac{P}{\mathrm e} m\sum_{k\ge0}j_k^{-\eta/P}\right)\le C^m.
\end{aligned}
\end{equation}
Using $r\rho=d$,
\[
g_k=\delta_k^\rho j_k^{-\beta}
=L_k^{-d}j_k^{a\rho-\beta}
=j_k^{-\eta}\bigl[L_k^{-d}j_k^{a\rho-\beta+\eta}\bigr].
\]
By \eqref{eq:absorb-size-log} and \eqref{eq:merger-counts}, for every $\gamma\in\Gamma$ we have
\begin{equation}\label{eq:virtualsizelog}
\begin{aligned}
\prod_{v\in{\mathcal T_\gamma\setminus\{F\}}}g_{\ell(v)}|v|^P
&=\left(\prod_{v\in{\mathcal T_\gamma\setminus\{F\}}}|v|^Pj_{\ell(v)}^{-\eta}\right)
\prod_{v\in{\mathcal T_\gamma\setminus\{F\}}}
\bigl[L_{\ell(v)}^{-d}j_{\ell(v)}^{a\rho-\beta+\eta}\bigr]\\
&\le C^m\prod_{k=1}^N
\bigl[L_{k-1}^{-d}j_{k-1}^{a\rho-\beta+\eta}\bigr]^{b_k(F)}.
\end{aligned}
\end{equation}

Fix $k$ and retain only the edges of $\mathcal E_F$ of length at most $L_k$. The retained edges form a connected graph on each $B\in\pi_k(F)$. Otherwise, since $B$ is connected in $G_k(F)$, an edge $\{x,y\}$ with $x,y\in B$ and $|x-y|\le L_k$ joins two distinct components formed by the retained tree edges. The unique path from $x$ to $y$ in $\mathcal E_F$ then contains an edge $e$ of length greater than $L_k$. Replacing $e$ by $\{x,y\}$ yields another tree on $F$ with strictly smaller total edge length, contradicting the choice of $\mathcal E_F$.
Therefore,
\[
\#\{\{x,y\}\in \mathcal E_F:|x-y|\le L_k\}
=\sum_{B\in\pi_k(F)}(|B|-1)=m-|\pi_k(F)|.
\]
\begin{equation}\label{eq:edge-scale-counts}
\begin{aligned}
\#\{\{x,y\}\in \mathcal E_F:L_{k-1}<|x-y|\le L_k\}
&=|\pi_{k-1}(F)|-|\pi_k(F)|=b_k(F),&&k\ge2,\\
\#\{\{x,y\}\in \mathcal E_F:|x-y|\le L_1\}
&=m-|\pi_1(F)|=b_1(F).
\end{aligned}
\end{equation}
By \eqref{eq:virtualsizepoly} under \eqref{eq:superparams}, or \eqref{eq:virtualsizelog} under \eqref{eq:critparams}, together with \eqref{eq:edge-scale-counts}, there exists a constant $C_1\ge1$, independent of $C_*$, such that
\begin{equation}\label{eq:single-choice-edge-bound}
\prod_{v\in{\mathcal T_\gamma\setminus\{F\}}}Cg_{\ell(v)}|v|^P
\le C_1^m\prod_{\{x,y\}\in \mathcal E_F}\frac{K(|x-y|)}{C_*},\qquad\gamma\in\Gamma.
\end{equation}
Choose $C_*\ge2C_1$. By \eqref{eq:single-choice-edge-bound}, Lemma~\ref{lem:heads}(iii), and $|\mathcal E_F|=m-1$, we obtain
\[
\begin{aligned}
&\sum_{\gamma\in\Gamma}\prod_{v\in\mathcal T_\gamma\setminus\{F\}}Cg_{\ell(v)}|v|^P\\
&\quad\le\sum_{\gamma\in\Gamma}C_1^m\prod_{\{x,y\}\in \mathcal E_F}\frac{K(|x-y|)}{C_*}\\
&\quad=|\Gamma|C_1^m C_*^{-(m-1)}\prod_{\{x,y\}\in \mathcal E_F}K(|x-y|)\\
&\quad\le C_1\left(\frac{2C_1}{C_*}\right)^{m-1}\prod_{\{x,y\}\in \mathcal E_F}K(|x-y|)\\
&\quad\le C_1\prod_{\{x,y\}\in \mathcal E_F}K(|x-y|).
\end{aligned}
\]
\medskip
(ii) For $x\in\bbZ^d$, set
\[
\mathcal A_1(x):=\{y\in\bbZ^d:0<|x-y|\le L_1\},\qquad
\mathcal A_k(x):=\{y\in\bbZ^d:L_{k-1}<|x-y|\le L_k\}\quad(k\ge2).
\]
Then
\begin{equation}\label{eq:tree-shell-count}
|\mathcal A_k(x)|\lesssim L_k^d.
\end{equation}
\smallskip\noindent\textit{Case 1: Assume \eqref{eq:superparams}.} Then $L_k\le2L_{k-1}^{\alpha}$ and $q:=a'\rho-\alpha d>0$. By \eqref{eq:Q-definition}, \eqref{eq:treekernel}, and \eqref{eq:tree-shell-count},
\[
\begin{aligned}
Q&=\mathrm e\sup_x\sum_{k\ge1}\sum_{y\in \mathcal A_k(x)}K(|x-y|)\\
&\lesssim C_*\sum_{k\ge1}L_k^dL_{k-1}^{-a'\rho}
\lesssim \sum_{k\ge1}L_{k-1}^{-q}\\
&\lesssim \sum_{k\ge1}L_0^{-q\alpha^{k-1}}
\xrightarrow[L_0\to\infty]{}0.
\end{aligned}
\]
\smallskip\noindent\textit{Case 2: Assume \eqref{eq:critparams}.} Then
\[
L_k=4L_{k-1},\qquad \eta=P+\tfrac12=2d+\rho+\tfrac32,
\qquad t:=2d+(a+1)\rho+\tfrac32-\beta<-1,
\]
where the last inequality follows from $\beta>3d+2+(a+1)\rho>2d+(a+1)\rho+\tfrac52$.
By \eqref{eq:Q-definition}, \eqref{eq:treekernel}, \eqref{eq:tree-shell-count}, and \eqref{eq:critparams}, we obtain
\[
Q\lesssim C_*\sum_{k\ge1}L_k^dL_{k-1}^{-d}j_{k-1}^{a\rho-\beta+\eta}
\lesssim \sum_{k\ge1}j_{k-1}^{t}
=\sum_{j\ge n_0}j^t
\xrightarrow[n_0\to\infty]{}0.
\]

\medskip
(iii) Fix $\mathcal E\in\mathfrak E(\{1,\ldots,m\})$ and $x_1=x$. If $m\ge2$, there is $j\ne1$ contained in exactly one pair $\{i,j\}\in\mathcal E$. Summing first over $x_j$ gives
\[
\begin{aligned}
\sum_{x_2,\ldots,x_m}\prod_{\{a,b\}\in\mathcal E}K(|x_a-x_b|)
&=\sum_{(x_a)_{a\notin\{1,j\}}}
\left(\sum_{x_j}K(|x_i-x_j|)\right)
\prod_{\{a,b\}\in\mathcal E\setminus\{\{i,j\}\}}K(|x_a-x_b|)\\
&\le\frac{Q}{\mathrm e}\sum_{(x_a)_{a\notin\{1,j\}}}
\prod_{\{a,b\}\in\mathcal E\setminus\{\{i,j\}\}}K(|x_a-x_b|)\\
&\le\cdots\le(Q/\mathrm e)^{m-1}.
\end{aligned}
\]
By Cayley's formula \cite[Proposition~5.3.2]{Stanley1999},
\[
|\mathfrak E(\{1,\ldots,m\})|=m^{m-2}.
\]
Each set $F\ni x$ with $|F|=m$ admits exactly $(m-1)!$ orderings $(x_1,\ldots,x_m)$ with $x_1=x$. Thus
\[
\begin{aligned}
\sum_{\substack{F\ni x\\|F|=m}}\sum_{\mathcal E\in\mathfrak E(F)}
\prod_{\{u,v\}\in\mathcal E}K(|u-v|)
&=\frac1{(m-1)!}\sum_{\mathcal E\in\mathfrak E(\{1,\ldots,m\})}
\sum_{\substack{x_2,\ldots,x_m\\x_i\ne x_j\ (1\le i<j\le m)}}\prod_{\{i,j\}\in\mathcal E}K(|x_i-x_j|)\\
&\le\frac1{(m-1)!}\sum_{\mathcal E\in\mathfrak E(\{1,\ldots,m\})}
\sum_{x_2,\ldots,x_m}\prod_{\{i,j\}\in\mathcal E}K(|x_i-x_j|)\\
&\le\frac{m^{m-2}}{(m-1)!}(Q/\mathrm e)^{m-1}\le Q^{m-1}.
\end{aligned}
\]
The last inequality follows from $m!\ge m^m\mathrm e^{-(m-1)}$.
\end{proof}

For a fixed finite nonempty $F\subset\bbZ^d$ and $n\ge1$, set
\[
W_{F,n}:=\left\{\omega:\ \pi_n(F)=\{F\},\quad
F=\bigsqcup_{B\in\mathcal G}B\quad\text{for some }\mathcal G\subseteq
\mathcal C_{n-1}(\omega)\setminus\mathcal P_{n-1}(\omega)\right\}.
\]
\begin{lemma}\label{lem:witness}
For $n\ge1$ and $1\le |F|<\infty$,
\begin{equation}\label{eq:witness}
\Prob(W_{F,n})\lesssim\sum_{\mathcal E\in\mathfrak E(F)}
\prod_{\{u,v\}\in\mathcal E}K(|u-v|).
\end{equation}
\end{lemma}
\begin{proof}
The case $|F|=1$ is immediate. Assume $|F|\ge2$.
If $\pi_n(F)\ne\{F\}$, then $W_{F,n}=\varnothing$ and \eqref{eq:witness} holds trivially. Hence we may assume that $\pi_n(F)=\{F\}$.
Set $N=n$ in the definitions preceding Lemma~\ref{lem:heads}.
Set $m:=|F|$ and choose $h_0\in F$, with $h_0=o$ if $o\in F$.
By $W_{F,n}\subseteq\mathcal H_{F,n-1}$ and Lemma~\ref{lem:replay}(ii),
\begin{equation}\label{eq:witness-history-agreement}
\omega\in W_{F,n}\quad\Longrightarrow\quad
(A_j^F,R_j^F)=(A_j,R_j),\qquad 0\le j\le n-1.
\end{equation}

On $W_{F,n}$, $F$ is a union of members of $\mathcal C_{n-1}\setminus\mathcal P_{n-1}$.
For $v\in\mathcal V(F)\setminus\{F\}$ with $o\notin v$ and $k:=\ell(v)\ge1$, Lemma~\ref{lem:replay}(iii) therefore gives $v\in\mathcal C_k\setminus\mathcal P_k$.
By \eqref{eq:replay}, \eqref{eq:vertex-spectral-data}, and \eqref{eq:witness-history-agreement} with $j=k-1$, we have
\[
M_v=S_v^{A_{k-1}^F}(E_*)=S_v^{A_{k-1}}(E_*).
\]
By \eqref{eq:algorithmtest}, \eqref{eq:schur-lipschitz}, and \eqref{eq:mesh}, with $p\ge1$, we obtain
\begin{equation}\label{eq:witness-positive-scale}
\begin{aligned}
v\in\mathcal C_k\setminus\mathcal P_k
&\Longrightarrow
\inf_{t\in I_k}\dist(0,\sigma(S_v^{A_{k-1}}(t)))<\delta_k|v|^p\\
&\Longrightarrow\dist(0,\sigma(M_v))
\le\delta_k|v|^p+4|v|h_k
\le\tfrac54\delta_k|v|^p<3\delta_k|v|^p.
\end{aligned}
\end{equation}
If $\ell(v)=0$, then $v=\{x\}$ with $x\in F\setminus\{o\}\subseteq R_0\setminus\{o\}$. By the definition of $A_0$ and \eqref{eq:mesh},
\begin{equation}\label{eq:witness-scale-zero}
|V_x+\lambda T(x,x)-E_*|\le2\delta_0+\delta_0/16\le3\delta_0.
\end{equation}
By \eqref{eq:witness-positive-scale} and \eqref{eq:witness-scale-zero}, we have
\[
W_{F,n}\subseteq
\bigcap_{\substack{v\in\mathcal V(F)\setminus\{F\}\\o\notin v}}
\{\sigma(M_v)\cap J_v\ne\varnothing\}.
\]
By Lemma~\ref{lem:integration}(ii) and (iii) and Lemma~\ref{lem:history-trees}(i), we obtain
\[
\begin{aligned}
\Prob(W_{F,n})
&\le\sum_{\substack{\gamma\in\Gamma\\h_\gamma(F)=h_0}}
\prod_{v\in{\mathcal T_\gamma\setminus\{F\}}}Cg_{\ell(v)}|v|^P\\
&\le\sum_{\gamma\in\Gamma}
\prod_{v\in\mathcal T_\gamma\setminus\{F\}}Cg_{\ell(v)}|v|^P\\
&\lesssim \prod_{\{u,v\}\in \mathcal E_F}K(|u-v|)
\le \sum_{\mathcal E\in\mathfrak E(F)}\prod_{\{u,v\}\in\mathcal E}K(|u-v|).
\end{aligned}
\]
\end{proof}

\begin{proof}[Proof of Proposition~\ref{prop:tails}]
By Lemma~\ref{lem:history-trees}(ii), the initial scale can be chosen so that $Q<1$.
The case $m=1$ is immediate.

Assume $m\ge2$. Fix $E\in\bbR$. We prove \eqref{eq:tails} and the almost sure finiteness of all components in $\mathcal C_n$ by induction on $n$.
For $n=0$, $\mathcal C_0=\{\{x\}:x\in\bbZ^d\}$. Assume
\[
\Prob\!\left(\forall B'\in\mathcal C_{n-1}\setminus\mathcal P_{n-1},
\quad |B'|<\infty\right)=1.
\]
Since $L_n\ge L_{n-1}$ for $n\ge2$, every $B\in\mathcal C_n$ satisfies
\[
B=\bigsqcup_{\substack{B'\in\mathcal C_{n-1}\setminus\mathcal P_{n-1}\\B'\subseteq B}}B'.
\]
For $x\in B$ and $|B|\ge m$, choose a finite set $S\subseteq B$ with
$x\in S$, $|S|\ge m$, and $\pi_n(S)=\{S\}$, by joining $m$ distinct points of $B$ with finitely many finite paths. Set
\[
F:=\bigcup_{\substack{B'\in\mathcal C_{n-1}\setminus\mathcal P_{n-1}\\B'\cap S\ne\varnothing}}B'.
\]
Since
\[
\#\{B'\in\mathcal C_{n-1}\setminus\mathcal P_{n-1}:B'\cap S\ne\varnothing\}\le|S|,
\]
almost surely,
\[
x\in S\subseteq F\subseteq B,\qquad
m\le|F|\le\sum_{\substack{B'\in\mathcal C_{n-1}\setminus\mathcal P_{n-1}\\B'\cap S\ne\varnothing}}|B'|<\infty,
\qquad\omega\in W_{F,n},
\]
and hence
\begin{equation}\label{eq:component-witness-cover}
\mathcal E_{x,n,m}
\subseteq\bigcup_{l\ge m}\ \bigcup_{\substack{F\ni x\\|F|=l}}W_{F,n}
\quad\text{almost surely}.
\end{equation}
By \eqref{eq:component-witness-cover}, Lemma~\ref{lem:witness}, and Lemma~\ref{lem:history-trees}(iii), we obtain
\[
\begin{aligned}
\Prob(\mathcal E_{x,n,m})
&\le\sum_{l\ge m}\sum_{\substack{F\ni x\\|F|=l}}\Prob(W_{F,n})\\
&\lesssim\sum_{l\ge m}\sum_{\substack{F\ni x\\|F|=l}}
\sum_{\mathcal E\in\mathfrak E(F)}\prod_{\{u,v\}\in\mathcal E}K(|u-v|)\\
&\lesssim\sum_{l\ge m}Q^{l-1}
\lesssim Q^{m-1}.
\end{aligned}
\]
Since
\[
\mathcal E_{x,n,m+1}\subseteq\mathcal E_{x,n,m},\qquad
\bigcap_{m\ge1}\mathcal E_{x,n,m}
=\{\omega:\exists B\in\mathcal C_n(\omega),\ x\in B,\ |B|=\infty\},
\]
it follows that
\begin{equation}\label{eq:no-infinite-component}
\Prob\{\exists B\in\mathcal C_n:x\in B,\ |B|=\infty\}
=\lim_{m\to\infty}\Prob(\mathcal E_{x,n,m})=0.
\end{equation}
Taking the union over $x\in\bbZ^d$ proves that all members of $\mathcal C_n$ are finite almost surely. This completes the induction on $n$ and proves (i).
Finally,
\[
J_n(E)=J_n(E')\quad\Longrightarrow\quad
\mathcal C_n(E,\omega)=\mathcal C_n(E',\omega).
\]
By \eqref{eq:no-infinite-component} and a countable union over $x\in\bbZ^d$, $n\ge1$, and $J\in\mathcal I_n$, we obtain (ii).
\end{proof}

\section{Stabilization of \texorpdfstring{$\Lambda_n$}{Lambda-n}}\label{sec:geometry}\label{sec:budget}
Let $I\subset\bbR$ be a bounded interval. For fixed $o$, the sets $A_n,R_n,\Lambda_n$ depend only on $(V_x)_{x\ne o}$. For sufficiently large initial scale, $Q<1$. Choose $C_{\mathrm g}>0$ so that
\begin{equation}\label{eq:geometry-constant}
-C_{\mathrm g}\log Q>\max\{d,a,r\}+1.
\end{equation}
For $y\in R_{n-1}(E,\omega)$, let $B_n(y;E,\omega)$ be the unique member of $\mathcal C_n(E,\omega)$ containing $y$. Define
\begin{equation}\label{eq:geometry}
\Gamma_n:=\left\{\omega:
\begin{array}{l}
\forall E\in I,\ \forall y\in R_{n-1}(E,\omega),\\[2pt]
|B_n(y;E,\omega)|\le C_{\mathrm g}[\log L_n+\log(2+|y-o|)]
\end{array}\right\}\in\mathcal F_o.
\end{equation}
By \eqref{eq:mesh},
\begin{equation}\label{eq:energy-cell-count}
\#\{J\in\mathcal I_n:J\cap I\ne\varnothing\}
\le |I|h_n^{-1}+2\le32|I|\delta_n^{-1}+2\lesssim(1+|I|)\delta_n^{-1}.
\end{equation}
For each $J\in\mathcal I_n$ with $J\cap I\ne\varnothing$, fix $E_J\in J\cap I$. By \eqref{eq:geometry}, Proposition~\ref{prop:tails}(i), and \eqref{eq:energy-cell-count}, we obtain
\[
\begin{aligned}
\Prob(\Gamma_n^c)
&\le\sum_{\substack{J\in\mathcal I_n\\J\cap I\ne\varnothing}}\sum_{y\in\bbZ^d}
\Prob\!\left\{\begin{array}{l}
y\in R_{n-1}(E_J,\omega),\\
|B_n(y;E_J,\omega)|>C_{\mathrm g}[\log L_n+\log(2+|y-o|)]
\end{array}\right\}\\
&\lesssim\sum_{\substack{J\in\mathcal I_n\\J\cap I\ne\varnothing}}
\sum_{y\in\bbZ^d}Q^{C_{\mathrm g}[\log L_n+\log(2+|y-o|)]}\\
&=\sum_{\substack{J\in\mathcal I_n\\J\cap I\ne\varnothing}}
\sum_{y\in\bbZ^d}L_n^{C_{\mathrm g}\log Q}(2+|y-o|)^{C_{\mathrm g}\log Q}\\
&\lesssim(1+|I|)\delta_n^{-1}L_n^{C_{\mathrm g}\log Q}
\sum_{y\in\bbZ^d}(2+|y-o|)^{C_{\mathrm g}\log Q}.
\end{aligned}
\]
For $k\ge0$,
\[
\#\{y\in\bbZ^d:2^k\le2+|y-o|<2^{k+1}\}\lesssim2^{kd}.
\]
By \eqref{eq:geometry-constant}, $C_{\mathrm g}\log Q<-d$, and hence
\[
\begin{aligned}
\sum_{y\in\bbZ^d}(2+|y-o|)^{C_{\mathrm g}\log Q}
&=\sum_{k\ge0}\sum_{\substack{y\in\bbZ^d\\2^k\le2+|y-o|<2^{k+1}}}
(2+|y-o|)^{C_{\mathrm g}\log Q}\\
&\lesssim\sum_{k\ge0}2^{k(d+C_{\mathrm g}\log Q)}<\infty.
\end{aligned}
\]
By \eqref{eq:superparams}, \eqref{eq:critparams}, and \eqref{eq:geometry-constant},
\[
\sum_{n\ge1}\delta_n^{-1}L_n^{C_{\mathrm g}\log Q}
=\begin{cases}
\displaystyle\sum_{n\ge1}L_n^{a+C_{\mathrm g}\log Q}<\infty,
&\text{under \eqref{eq:superparams}},\\[4pt]
\displaystyle\sum_{n\ge1}j_n^{-a}4^{j_n(r+C_{\mathrm g}\log Q)}<\infty,
&\text{under \eqref{eq:critparams}}.
\end{cases}
\]
Consequently,
\begin{equation}\label{eq:geometry-summability}
\sum_{n\ge1}\Prob(\Gamma_n^c)<\infty.
\end{equation}
For $C_U>0$, set
\begin{equation}\label{eq:Un}
U_n:=\begin{cases}
\{x\in\bbZ^d:0<|x-o|\le C_UL_{n+1}\},&\text{under \eqref{eq:superparams}},\\[2pt]
\{x\in\bbZ^d:0<|x-o|\le C_Uj_nL_n\},&\text{under \eqref{eq:critparams}}.
\end{cases}
\end{equation}
Thus,
\begin{equation}\label{eq:Un-cardinality}
|U_n|\lesssim\begin{cases}
L_{n+1}^d\lesssim L_n^{\alpha d},&\text{under \eqref{eq:superparams}},\\
(j_nL_n)^d=j_n^dL_n^d,&\text{under \eqref{eq:critparams}}.
\end{cases}
\end{equation}
\begin{lemma}\label{lem:neighbor-block}
For $C_U$ sufficiently large, if $n\ge1$, $E\in I$, $\omega\in\Gamma_n$, and $\Lambda_{n+1}(E,\omega)\ne\Lambda_n(E,\omega)$, then there exists $B\in\mathcal C_n(E,\omega)\setminus\mathcal P_n(E,\omega)$ such that
\[
B\subseteq U_n,\qquad |B|\lesssim\log L_n.
\]
\end{lemma}
\begin{proof}
Taking $y=o$ in \eqref{eq:geometry}, we obtain
\begin{equation}\label{eq:coregeometry}
\begin{aligned}
|\Lambda_n|&\le C_{\mathrm g}(\log L_n+\log2)\lesssim\log L_n,\\
\diam \Lambda_n&\le(|\Lambda_n|-1)L_n\lesssim L_n\log L_n.
\end{aligned}
\end{equation}
By the definitions of $\mathcal C_n$ and $\Lambda_n$,
\[
\begin{aligned}
\Lambda_{n+1}(E)\ne \Lambda_n(E)\quad\Longrightarrow\quad
\exists B\in\mathcal C_n(E)\setminus\mathcal P_n(E):\quad
B\ne \Lambda_n(E),\quad\dist(B,\Lambda_n(E))\le L_{n+1}.
\end{aligned}
\]
Choose $x\in \Lambda_n(E)$ and $y\in B$ with $|x-y|\le L_{n+1}$. On $\Gamma_n$, \eqref{eq:coregeometry} gives
\begin{equation}\label{eq:neighbor-distance}
|y-o|\le|y-x|+|x-o|\le L_{n+1}+\diam\Lambda_n
\lesssim L_{n+1}+L_n\log L_n.
\end{equation}
By \eqref{eq:neighbor-distance}, \eqref{eq:superparams}, and \eqref{eq:critparams},
\begin{equation}\label{eq:neighbor-log-distance}
\log(2+|y-o|)
\lesssim1+\log L_{n+1}+\log(1+\log L_n)\lesssim\log L_n.
\end{equation}
By \eqref{eq:geometry}, \eqref{eq:neighbor-distance}, and \eqref{eq:neighbor-log-distance}, we obtain
\begin{equation}\label{eq:neighbor-block-geometry}
\begin{aligned}
|B|&\le C_{\mathrm g}[\log L_n+\log(2+|y-o|)]\lesssim\log L_n,\\
\diam B&\le(|B|-1)L_n\lesssim L_n\log L_n,\\
|z-o|&\le|z-y|+|y-o|\le\diam B+|y-o|\\
&\lesssim L_{n+1}+L_n\log L_n,\qquad z\in B.
\end{aligned}
\end{equation}
Since $L_n\log L_n=o(L_{n+1})$ under \eqref{eq:superparams}, whereas $L_{n+1}=4L_n$ and $\log L_n=j_n\log4$ under \eqref{eq:critparams},
\[
L_{n+1}+L_n\log L_n\lesssim
\begin{cases}
L_{n+1},&\text{under \eqref{eq:superparams}},\\
j_nL_n,&\text{under \eqref{eq:critparams}}.
\end{cases}
\]
Since $B\ne\Lambda_n(E,\omega)$, we have $o\notin B$. Thus $B\subseteq U_n$ for $C_U$ sufficiently large, and the size bound follows from \eqref{eq:neighbor-block-geometry}.
\end{proof}

For finite $U\subset\bbZ^d\setminus\{o\}$ and a Borel set $J\subseteq\bbR$, define
\[
\eta_{H^{(o)},U}(J):=\sum_{x\in U}\langle e_x,\one_J(H^{(o)})e_x\rangle,
\qquad\eta_{H^{(o)},U}(\bbR)=\sum_{x\in U}\|e_x\|_2^2=|U|.
\]
\begin{lemma}\label{lem:quasimode}
There exist $C_\tau,c>0$ such that, if $E\in I$, $\omega\in\Gamma_n$, and $\Lambda_{n+1}(E,\omega)\ne \Lambda_n(E,\omega)$, the following hold.
\begin{enumerate}
\item[(i)] There exists $f\in D(H^{(o)})$ satisfying
\begin{equation}\label{eq:physicalmode}
\|\one_{U_n}f\|_2\ge1,\quad1\le\|f\|_2\lesssim\sqrt{\log L_n},
\quad\|(H^{(o)}-E)f\|_2\le C_\tau\delta_n(\log L_n)^p.
\end{equation}
\item[(ii)] One has
\begin{equation}\label{eq:heavy}
\eta_{H^{(o)},U_n}\!\left([E-2C_\tau\delta_n(\log L_n)^p,E+2C_\tau\delta_n(\log L_n)^p]\right)
\ge\frac c{\log L_n}.
\end{equation}
\end{enumerate}
\end{lemma}
\begin{proof}
(i) By Lemma~\ref{lem:neighbor-block}, there exists $B\in\mathcal C_n(E,\omega)\setminus\mathcal P_n(E,\omega)$ with $B\subseteq U_n$ and $|B|\lesssim\log L_n$. Since $o\notin B$ and $B\notin\mathcal P_n(E,\omega)$, \eqref{eq:algorithmtest} gives
\[
\inf_{t\in I_n}\dist(0,\sigma(S_B^{A_{n-1}}(t)))<\delta_n|B|^p.
\]
By Lemma~\ref{lem:center},
\begin{equation}\label{eq:quasimode-spectral-distance}
\dist(0,\sigma(S_B^{A_{n-1}}(E)))
\le\sup_{t\in I_n}\dist(0,\sigma(S_B^{A_{n-1}}(t)))\lesssim\delta_n|B|^p.
\end{equation}
Choose $u\in\ell^2(B)$ and $\xi\in\bbR$ such that
\[
S_B^{A_{n-1}}(E)u=\xi u,\qquad\|u\|_2=1,\qquad
|\xi|=\dist(0,\sigma(S_B^{A_{n-1}}(E))).
\]
By \eqref{eq:quasimode-spectral-distance},
\begin{equation}\label{eq:old-block-residual}
\|S_B^{A_{n-1}}(E)u\|_2=|\xi|
=\dist(0,\sigma(S_B^{A_{n-1}}(E)))\lesssim\delta_n|B|^p.
\end{equation}
Since $E\in I_n$ and $B\subseteq R_n$, Proposition~\ref{prop:detinduction}(ii) gives
\begin{equation}\label{eq:block-schur-change}
\begin{aligned}
\|S_B^{A_n}(E)-S_B^{A_{n-1}}(E)\|
&\le |B|\max_{x,y\in B}|S^{A_n}(E;x,y)-S^{A_{n-1}}(E;x,y)|\\
&\lesssim\lambda^2\delta_n^{-1}L_n^{-2r}|B|\\
&\le (\lambda\delta_n^{-1}L_n^{-r})^2\delta_n|B|^p
\lesssim\delta_n|B|^p.
\end{aligned}
\end{equation}
Here we used $p\ge1$ and the uniform bound on $\delta_n^{-1}L_n^{-r}$ from \eqref{eq:scale-summability}.
By \eqref{eq:old-block-residual}, \eqref{eq:block-schur-change}, and $\|u\|_2=1$, we obtain
\begin{equation}\label{eq:interior-block-residual}
\|\one_BS^{A_n}(E)u\|_2
\le\|S_B^{A_{n-1}}(E)u\|_2
+\|S_B^{A_n}(E)-S_B^{A_{n-1}}(E)\|
\lesssim\delta_n|B|^p.
\end{equation}

We next estimate $\|\one_{R_n\setminus B}S^{A_n}(E)u\|_2$. Partition $\bbZ^d$ into lattice cubes of side length $L_n$, given by
\[
Q_{n,k}:=L_nk+\{0,\ldots,L_n-1\}^d,\qquad k\in\bbZ^d.
\]
Here $L_n\in\mathbb N$, $\bbZ^d=\bigsqcup_k Q_{n,k}$, and $\diam Q_{n,k}=L_n-1<L_n$. Thus
\[
Q_{n,k}\cap R_n\ne\varnothing\quad\Longrightarrow\quad
\exists B'\in\mathcal C_n\setminus\mathcal P_n:\quad Q_{n,k}\cap R_n\subseteq B'.
\]
For $z\in B\subseteq U_n$, set
\[
\mathcal A_j(z):=\{y\in R_n\setminus B:2^jL_n<|y-z|\le2^{j+1}L_n\},\qquad j\ge0.
\]
Since $\dist(B,R_n\setminus B)>L_n$,
\[
R_n\setminus B=\bigsqcup_{j\ge0}\mathcal A_j(z).
\]
By \eqref{eq:neighbor-block-geometry}, \eqref{eq:superparams}, and \eqref{eq:critparams}, $\log(2+|z-o|)\lesssim\log L_n$. For $y\in\mathcal A_j(z)$,
\begin{equation}\label{eq:shell-log}
\begin{aligned}
\log(2+|y-o|)
&\le\log(2+|z-o|+2^{j+1}L_n)\\
&\le\log(2+|z-o|)+\log(1+2^{j+1}L_n)\\
&\lesssim\log L_n+\log L_n+(j+2)\log2\\
&\lesssim\log L_n+j+1.
\end{aligned}
\end{equation}
For every $k\in\bbZ^d$ with $Q_{n,k}\cap\mathcal A_j(z)\ne\varnothing$, choose $y\in Q_{n,k}\cap\mathcal A_j(z)$. Then $Q_{n,k}\cap R_n\subseteq B_n(y;E)$. By \eqref{eq:geometry} and \eqref{eq:shell-log},
\begin{equation}\label{eq:cube-count}
|Q_{n,k}\cap R_n|\le|B_n(y;E)|
\le C_{\mathrm g}[\log L_n+\log(2+|y-o|)]
\lesssim\log L_n+j+1.
\end{equation}
\begin{equation}\label{eq:shell-cubes}
\#\{k\in\bbZ^d:Q_{n,k}\cap\mathcal A_j(z)\ne\varnothing\}
\lesssim\frac{(2^{j+1}L_n)^d}{L_n^d}\lesssim2^{jd}.
\end{equation}
By \eqref{eq:cube-count} and \eqref{eq:shell-cubes},
\begin{equation}\label{eq:shell-point-count}
|\mathcal A_j(z)|=\sum_{k\in\bbZ^d}|Q_{n,k}\cap\mathcal A_j(z)|
\lesssim2^{jd}(\log L_n+j+1).
\end{equation}
By Proposition~\ref{prop:detinduction}(ii) and \eqref{eq:shell-point-count}, using $2r>d$ and $\log L_n\ge1$, we obtain
\begin{equation}\label{eq:outgoing}
\begin{aligned}
\sum_{y\in R_n\setminus B}|S^{A_n}(E;y,z)|^2
&=\sum_{j\ge0}\sum_{y\in\mathcal A_j(z)}|S^{A_n}(E;y,z)|^2\\
&\lesssim\lambda^2L_n^{-2r}\sum_{j\ge0}2^{-2jr}|\mathcal A_j(z)|\\
&\lesssim\lambda^2L_n^{-2r}\sum_{j\ge0}2^{j(d-2r)}(\log L_n+j+1)\\
&\lesssim\lambda^2(\log L_n)L_n^{-2r},
\end{aligned}
\end{equation}
By \eqref{eq:outgoing}, \eqref{eq:neighbor-block-geometry}, and Cauchy--Schwarz,
\begin{equation}\label{eq:exterior-block-residual}
\begin{aligned}
\|\one_{R_n\setminus B}S^{A_n}(E)u\|_2
&\le\sum_{z\in B}|u_z|\left(\sum_{y\in R_n\setminus B}|S^{A_n}(E;y,z)|^2\right)^{1/2}\\
&\lesssim\lambda\sqrt{\log L_n}L_n^{-r}\sum_{z\in B}|u_z|\\
&\lesssim\lambda\sqrt{|B|\log L_n}L_n^{-r}\|u\|_2\\
&\lesssim\lambda(\log L_n)L_n^{-r}.
\end{aligned}
\end{equation}

By \eqref{eq:superparams} and \eqref{eq:critparams}, we have
\begin{equation}\label{eq:residual-scale-comparison}
\frac{\lambda(\log L_n)L_n^{-r}}{\delta_n(\log L_n)^p}
=\begin{cases}
\lambda L_n^{a-r}(\log L_n)^{1-p}\lesssim1,&\text{under \eqref{eq:superparams}},\\
\lambda j_n^{-a}(\log L_n)^{1-p}\lesssim1,&\text{under \eqref{eq:critparams}}.
\end{cases}
\end{equation}
Combining \eqref{eq:interior-block-residual}, \eqref{eq:exterior-block-residual}, \eqref{eq:residual-scale-comparison}, and \eqref{eq:neighbor-block-geometry}, we obtain
\[
\begin{aligned}
\|S^{A_n}(E)u\|_2
&\le\|\one_BS^{A_n}(E)u\|_2+\|\one_{R_n\setminus B}S^{A_n}(E)u\|_2\\
&\lesssim\delta_n|B|^p+\lambda(\log L_n)L_n^{-r}
\lesssim\delta_n(\log L_n)^p.
\end{aligned}
\]
Choose $C_\tau>0$ sufficiently large that
\begin{equation}\label{eq:full-residual}
\|S^{A_n}(E)u\|_2\le C_\tau\delta_n(\log L_n)^p.
\end{equation}
Set
\[
f:=\sum_{b\in B}u_b\ell_b^{A_n}(E)^*
=\begin{pmatrix}u\\-(H_{A_n}-E)^{-1}H_{A_nR_n}u\end{pmatrix}
\quad\text{in }\ell^2(R_n)\oplus\ell^2(A_n).
\]
By Lemma~\ref{lem:physical-lifts}(i), $f\in D(H)$, $f|_B=u$, and $f(o)=0$. By Proposition~\ref{prop:detinduction}(ii), \eqref{eq:neighbor-block-geometry}, and $w\ge1$,
\begin{equation}\label{eq:reconstructed-vector-norm}
\begin{aligned}
1=\|u\|_2=\|\one_Bf\|_2
&\le\|\one_{U_n}f\|_2\le\|f\|_2\le\|f\|_1\\
&\le\sum_{b\in B}|u_b|\sum_y|\ell_b^{A_n}(E;y)|w(b-y)\\
&\le2\sum_{b\in B}|u_b|\le2\sqrt{|B|}\,\|u\|_2=2\sqrt{|B|}\\
&\lesssim\sqrt{\log L_n}.
\end{aligned}
\end{equation}
In $\ell^2(R_n)\oplus\ell^2(A_n)$,
\[
(H-E)f=\begin{pmatrix}S^{A_n}(E)u\\0\end{pmatrix}.
\]
Since $f(o)=0$, we identify $f$ with its restriction in $D(H^{(o)})$. By \eqref{eq:full-residual},
\begin{equation}\label{eq:physical-vector-residual}
\|(H^{(o)}-E)f\|_2\le\|(H-E)f\|_2
=\|S^{A_n}(E)u\|_2\le C_\tau\delta_n(\log L_n)^p.
\end{equation}
\medskip
(ii) Set
\[
P_E:=\one_{[E-2C_\tau\delta_n(\log L_n)^p,E+2C_\tau\delta_n(\log L_n)^p]}(H^{(o)}).
\]
By the spectral theorem and \eqref{eq:physical-vector-residual}, we obtain
\begin{equation}\label{eq:spectral-projection-error}
\begin{aligned}
\|(1-P_E)f\|_2^2
&=\int_{|\xi-E|>2C_\tau\delta_n(\log L_n)^p}d\mu_{H^{(o)},f}(\xi)\\
&\le[2C_\tau\delta_n(\log L_n)^p]^{-2}
\int_{\bbR}|\xi-E|^2\,d\mu_{H^{(o)},f}(\xi)\\
&=[2C_\tau\delta_n(\log L_n)^p]^{-2}\|(H^{(o)}-E)f\|_2^2\le\tfrac14.
\end{aligned}
\end{equation}
By \eqref{eq:reconstructed-vector-norm} and \eqref{eq:spectral-projection-error},
\[
\|\one_{U_n}P_Ef\|_2
\ge\|\one_{U_n}f\|_2-\|\one_{U_n}(1-P_E)f\|_2
\ge1-\|(1-P_E)f\|_2\ge\tfrac12.
\]
Thus
\begin{equation}\label{eq:projected-local-mass}
\begin{aligned}
\frac14&\le\|\one_{U_n}P_Ef\|_2^2
=\sum_{x\in U_n}|\langle P_Ee_x,f\rangle|^2\\
&\le\|f\|_2^2\sum_{x\in U_n}\|P_Ee_x\|_2^2
=\|f\|_2^2\eta_{H^{(o)},U_n}([E-2C_\tau\delta_n(\log L_n)^p,E+2C_\tau\delta_n(\log L_n)^p]).
\end{aligned}
\end{equation}
By \eqref{eq:projected-local-mass} and \eqref{eq:reconstructed-vector-norm},
\[
\eta_{H^{(o)},U_n}([E-2C_\tau\delta_n(\log L_n)^p,E+2C_\tau\delta_n(\log L_n)^p])
\ge\frac1{4\|f\|_2^2}\gtrsim\frac1{\log L_n}.
\]
Choosing $c>0$ sufficiently small proves (ii).
\end{proof}

For $\tau,\kappa>0$ and a finite positive Borel measure $\eta$ on $\bbR$, set
\[
J_k:=[k\tau,(k+1)\tau),\quad J_k^*:=[(k-2)\tau,(k+3)\tau],\quad k\in\bbZ,
\qquad\mathcal K(\eta):=\{k\in\bbZ:\eta(J_k^*)\ge\kappa\}.
\]
\begin{lemma}\label{lem:cover}
Let $\eta$ be a finite positive Borel measure on $\bbR$, and let $\tau,\kappa>0$. Then
\[
\{E\in\bbR:\eta([E-2\tau,E+2\tau])\ge\kappa\}
\subseteq\bigcup_{k\in\mathcal K(\eta)}J_k,\qquad
|\mathcal K(\eta)|\le\frac{6\eta(\bbR)}{\kappa}.
\]
\end{lemma}
\begin{proof}
For $E\in J_k$,
\[
[E-2\tau,E+2\tau]\subseteq J_k^*.
\]
Thus $\eta([E-2\tau,E+2\tau])\ge\kappa$ implies $k\in\mathcal K(\eta)$, proving the inclusion.
Moreover,
\[
E\in J_k^*\quad\Longleftrightarrow\quad E/\tau-3\le k\le E/\tau+2,
\]
and hence
\[
\sum_{k\in\bbZ}\one_{J_k^*}(E)\le6.
\]
Tonelli's theorem gives
\[
\begin{aligned}
\kappa|\mathcal K(\eta)|
&\le\sum_{k\in\mathcal K(\eta)}\eta(J_k^*)
=\int_{\bbR}\sum_{k\in\mathcal K(\eta)}\one_{J_k^*}(E)\,d\eta(E)\\
&\le\int_{\bbR}\sum_{k\in\bbZ}\one_{J_k^*}(E)\,d\eta(E)\le6\eta(\bbR).
\end{aligned}
\]
This proves the bound.
\end{proof}

\begin{proof}[Proof of Proposition~\ref{prop:stabilization}]
With $C_\tau,c>0$ as in Lemma~\ref{lem:quasimode}, for $k\in\bbZ$, set
\[
\begin{aligned}
J_{n,k}&:=[kC_\tau\delta_n(\log L_n)^p,(k+1)C_\tau\delta_n(\log L_n)^p),\\
J_{n,k}^*&:=[(k-2)C_\tau\delta_n(\log L_n)^p,(k+3)C_\tau\delta_n(\log L_n)^p],\\
\mathcal K_n&:=\{k\in\bbZ:\eta_{H^{(o)},U_n}(J_{n,k}^*)\ge c/(\log L_n)\}.
\end{aligned}
\]
Since $\eta_{H^{(o)},U_n}(J_{n,k}^*)$ is $\mathcal F_o$-measurable, so is
\[
\one_{\{k\in\mathcal K_n\}}
=\one_{[c/\log L_n,\infty)}\!\bigl(\eta_{H^{(o)},U_n}(J_{n,k}^*)\bigr).
\]
By Lemmas~\ref{lem:quasimode} and~\ref{lem:cover},
\begin{equation}\label{eq:growth-cover}
\begin{aligned}
|J_{n,k}|&=C_\tau\delta_n(\log L_n)^p,\qquad
|\mathcal K_n|\le6c^{-1}|U_n|\log L_n,\\
\omega\in\Gamma_n\quad&\Longrightarrow\quad
\{E\in I:\Lambda_{n+1}(E,\omega)\ne \Lambda_n(E,\omega)\}
\subseteq\bigcup_{k\in\mathcal K_n}J_{n,k}.
\end{aligned}
\end{equation}

By Remark~\ref{rem:measurability}, the indicator of $\{\Lambda_{n+1}(E,\omega)\ne\Lambda_n(E,\omega)\}$ is jointly measurable in $(\omega,E)$. For fixed $(V_x)_{x\ne o}$, let $\nu_{o,t,H^{(o)}}$ denote the spectral measure at $e_o$ with $V_o=t$. Conditional on $\mathcal F_o$, $\mathcal K_n$ is fixed. By \eqref{eq:growth-cover} and Lemma~\ref{lem:average},
\[
\begin{aligned}
\E\left[\left.\int_I\one_{\Gamma_n}\one_{\{\Lambda_{n+1}\ne \Lambda_n\}}\,d\nu_{\omega,o}\right|\mathcal F_o\right]
&\le\sum_{k\in\mathcal K_n}\int\nu_{o,t,H^{(o)}}(J_{n,k})\,d\mu(t)\\
&\lesssim|\mathcal K_n|\Phi\!\left(C_\tau\delta_n(\log L_n)^p\right)\\
&\lesssim|U_n|(\log L_n)\Phi\!\left(C_\tau\delta_n(\log L_n)^p\right).
\end{aligned}
\]
Taking expectations gives
\begin{equation}\label{eq:budget}
\E\int_I\one_{\Gamma_n}\one_{\{\Lambda_{n+1}(E)\ne \Lambda_n(E)\}}\,d\nu_{\omega,o}(E)
\lesssim|U_n|(\log L_n)\Phi\!\left(C_\tau\delta_n(\log L_n)^p\right).
\end{equation}
Under \eqref{eq:superparams}, \eqref{eq:Un-cardinality} gives $|U_n|\lesssim L_n^{\alpha d}$, and $\delta_n=L_n^{-a}$. Hence
\begin{equation}\label{eq:budgetsuper}
|U_n|(\log L_n)\Phi\!\left(C_\tau\delta_n(\log L_n)^p\right)
\lesssim L_n^{\alpha d}(\log L_n)[L_n^{-a}(\log L_n)^p]^\rho
=L_n^{\alpha d-a\rho}(\log L_n)^{1+p\rho}.
\end{equation}
Under \eqref{eq:critparams}, \eqref{eq:Un-cardinality} gives $|U_n|\lesssim j_n^dL_n^d$, $\log L_n=j_n\log4$, and
\[
C_\tau\delta_n(\log L_n)^p\asymp L_n^{-r}j_n^{a+p},\qquad
\log\!\left(\frac1{C_\tau\delta_n(\log L_n)^p}\right)\asymp j_n.
\]
Since $r\rho=d$ and $p\rho=(2r+1)\rho=2d+\rho$,
\begin{equation}\label{eq:budgetcritical}
\begin{aligned}
|U_n|(\log L_n)\Phi\!\left(C_\tau\delta_n(\log L_n)^p\right)
&\lesssim j_n^dL_n^dj_n(L_n^{-r}j_n^{a+p})^\rho j_n^{-\beta}\\
&=L_n^{d-r\rho}j_n^{d+1+(a+p)\rho-\beta}
=j_n^{3d+1+(a+1)\rho-\beta}.
\end{aligned}
\end{equation}
Since $\alpha d<a'\rho<a\rho$ and $\beta>3d+2+(a+1)\rho$ by \eqref{eq:superparams}--\eqref{eq:critparams},
\[
\sum_nL_n^{\alpha d-a\rho}(\log L_n)^{1+p\rho}<\infty,\qquad
\sum_nj_n^{3d+1+(a+1)\rho-\beta}<\infty.
\]
By \eqref{eq:budget}, \eqref{eq:budgetsuper}, and \eqref{eq:budgetcritical}, we obtain
\begin{equation}\label{eq:good-growth-summability}
\begin{aligned}
&\sum_{n\ge1}\E\left[\int_I\one_{\Gamma_n}
\one_{\{\Lambda_{n+1}(E)\ne\Lambda_n(E)\}}\,d\nu_{\omega,o}(E)\right]\\
&\qquad\lesssim\sum_{n\ge1}|U_n|(\log L_n)\Phi\!\left(C_\tau\delta_n(\log L_n)^p\right)<\infty.
\end{aligned}
\end{equation}

Since $\nu_{\omega,o}(\bbR)=1$, we have
\begin{equation}\label{eq:bad-growth}
\E\int_I\one_{\Gamma_n^c}\one_{\{\Lambda_{n+1}\ne \Lambda_n\}}\,d\nu_{\omega,o}
\le\E[\one_{\Gamma_n^c}\nu_{\omega,o}(\bbR)]
=\Prob(\Gamma_n^c).
\end{equation}
Combining \eqref{eq:good-growth-summability} with \eqref{eq:bad-growth} and using \eqref{eq:geometry-summability}, we obtain
\begin{equation}\label{eq:integratedgrowth}
\E\int_I\sum_{n\ge1}\one_{\{\Lambda_{n+1}(E)\ne\Lambda_n(E)\}}\,d\nu_{\omega,o}(E)<\infty.
\end{equation}
By \eqref{eq:integratedgrowth}, for $\Prob$-almost every $\omega$,
\begin{equation}\label{eq:finitely-many-core-changes}
\sum_{n\ge1}\one_{\{\Lambda_{n+1}(E,\omega)\ne\Lambda_n(E,\omega)\}}<\infty
\quad\text{for }\nu_{\omega,o}\text{-almost every }E\in I.
\end{equation}
By \eqref{eq:finitely-many-core-changes} and Proposition~\ref{prop:tails}(ii), there are $N=N(E,\omega)$ and a finite set $\Lambda_\infty=\Lambda_\infty(E,\omega)\ni o$ such that $\Lambda_n=\Lambda_\infty$ for $n\ge N$.

If $x\in\bigcap_{n\ge0}R_n$, choose $n\ge N$ so large that $L_n\ge|x-o|$. Since $x,o\in R_{n-1}$, they belong to the same member of $\mathcal C_n$, and hence $x\in\Lambda_n=\Lambda_\infty$. Conversely, $\Lambda_\infty\subseteq R_n$ for every $n$. Thus
\begin{equation}\label{eq:persistent}
\bigcap_nR_n=\Lambda_\infty.
\end{equation}
\end{proof}

\appendix
\section{An example of a single-site distribution}\label{sec:examples}
Fix $0<\rho<1$ and $\beta>0$.

\begin{example}\label{ex:density}
Choose $a\in(0,1)$ such that $\log(1/a)>\beta/(1-\rho)$ and define
\[
\begin{gathered}
d\mu(v)=f(v)\,dv,\qquad f(v):=c_{\rho,\beta,a}v^{\rho-1}[\log(1/v)]^{-\beta}\one_{(0,a)}(v),\\
c_{\rho,\beta,a}^{-1}:=\int_0^a v^{\rho-1}[\log(1/v)]^{-\beta}\,dv.
\end{gathered}
\]
The density $f$ satisfies
\[
\frac d{dv}\log f(v)
=\frac1v\left(\rho-1+\frac\beta{\log(1/v)}\right)<0,\qquad 0<v<a.
\]
Thus, for $0<h<a$,
\begin{align*}
S_\mu(h) &= \int_0^h f(v)\,dv
\lesssim [\log(1/h)]^{-\beta}\int_0^h v^{\rho-1}\,dv
\lesssim h^\rho[\log(1/h)]^{-\beta},\\
S_\mu(h) &\ge \int_{h/2}^h f(v)\,dv
\gtrsim h^\rho[\log(2/h)]^{-\beta}
\asymp h^\rho[\log(1/h)]^{-\beta}.
\end{align*}
Consequently,
\[
S_\mu(h)\asymp h^\rho[\log(1/h)]^{-\beta}\qquad(h\downarrow0).
\]
For every $\rho'>\rho$,
\[
\frac{S_\mu(h)}{h^{\rho'}}
\gtrsim h^{\rho-\rho'}[\log(1/h)]^{-\beta}
\xrightarrow[h\downarrow0]{}\infty.
\]
Hence $\mu$ is absolutely continuous, satisfies \eqref{eq:logholder}, and is $\rho$-H\"older continuous, but is not $\rho'$-H\"older continuous for any $\rho'>\rho$.
\end{example}

\section*{Competing interests}
The authors declare that they have no conflict of interest.
\section*{Financial support}
The work of Y. Shi and H. Jiang was supported in part by the National Natural Science Foundation of China (Grant No. 12522110).
\section*{Data availability}
The manuscript has no associated data.
\section*{AI statement}
The authors declare that the main ideas of this paper are their own. ChatGPT 6.1 sol (OpenAI) was used to assist with literature searches, language editing, and checking calculations and mathematical arguments. The authors reviewed and verified all AI-assisted material included in the paper and take full responsibility for the accuracy, originality, and integrity of the entire paper.
\bibliographystyle{localalpha}
\bibliography{references}
\end{document}